\let\ComplexMPNNbibliographystyle\bibliographystyle
\renewcommand{\bibliographystyle}[1]{\ComplexMPNNbibliographystyle{complexmpnn-mathphys-num}}
\documentclass[pdflatex,sn-mathphys-num]{sn-jnl}%
\let\bibliographystyle\ComplexMPNNbibliographystyle

\ifdefined\pdfsuppressptexinfo\pdfsuppressptexinfo=8\relax\fi
\usepackage{graphicx}%
\usepackage{multirow}%
\usepackage{amsmath,amssymb,amsfonts}%
\usepackage{amsthm}%
\usepackage{mathrsfs}%
\usepackage[title]{appendix}%
\usepackage[table,xcdraw]{xcolor}  %
\usepackage{textcomp}%
\usepackage{manyfoot}%
\usepackage{booktabs}%
\usepackage{algorithm}%
\usepackage{algorithmicx}%
\usepackage{algpseudocode}%
\usepackage{listings}%
\usepackage{makecell}%
\usepackage{subcaption}%
\usepackage{array}%
\usepackage{tabularx}%
\usepackage{float}%

\newenvironment{mainfigure}[1][1.18]{%
  \begin{figure}[htbp]\centering
  \hbox to \textwidth\bgroup\hss
  \begin{minipage}{#1\textwidth}\centering
  \captionsetup{font=small}%
}{%
  \end{minipage}\hss\egroup
  \end{figure}%
}

\theoremstyle{thmstyleone}%

\theoremstyle{thmstyletwo}%

\theoremstyle{thmstylethree}%

\begin{document}

\title[Scalable and universal biomolecular inverse folding with ComplexMPNN]{Scalable and universal biomolecular inverse folding with ComplexMPNN}

\author[1,6]{\fnm{Yijie} \sur{Zhang}}\email{yj.zhang@mail.mcgill.ca}
\equalcont{These authors contributed equally to this work.}

\author[3]{\fnm{Pengcheng} \sur{Li}}
\equalcont{These authors contributed equally to this work.}

\author[8]{\fnm{Yanyi} \sur{Wang}}
\equalcont{These authors contributed equally to this work.}

\author[2]{\fnm{Lingdong} \sur{Shen}}
\equalcont{These authors contributed equally to this work.}

\author[11,12]{\fnm{Tongyue} \sur{Xu}}
\equalcont{These authors contributed equally to this work.}

\author[3]{\fnm{Wenjie} \sur{Yan}}
\equalcont{These authors contributed equally to this work.}

\author[2]{\fnm{Qi} \sur{Liu}}

\author[3]{\fnm{Dongxu} \sur{Zhang}}

\author[7]{\fnm{Jue} \sur{Wang}}

\author[10]{\fnm{Tang} \sur{Liu}}

\author[3]{\fnm{Shaohua} \sur{Ma}}

\author[5]{\fnm{Asher} \sur{Qin}}

\author[13]{\fnm{Odin} \sur{Zhang}}

\author[4]{\fnm{Conghui} \sur{He}}

\author*[8,9]{\fnm{Hongmei} \sur{Wang}}\email{wanghm@ioz.ac.cn}

\author*[2]{\fnm{Jinren} \sur{Ni}}\email{nijinren@iee.pku.edu.cn}

\author*[1,6]{\fnm{Mathieu} \sur{Blanchette}}\email{blanchem@cs.mcgill.ca}

\author*[5]{\fnm{Cheng} \sur{Tan}}\email{chengtan9907@gmail.com}

\affil[1]{\orgname{McGill University}}

\affil[2]{\orgname{Peking University}}

\affil[3]{\orgname{Tsinghua University}}

\affil[4]{\orgname{Shanghai Artificial Intelligence Laboratory}}

\affil[5]{\orgname{Tencent}}

\affil[6]{\orgname{Mila - Quebec AI Institute}}

\affil[7]{\orgname{Zhejiang University}}

\affil[8]{\orgname{University of Chinese Academy of Sciences}}

\affil[9]{\orgname{Beijing Institute for Stem Cell and Regenerative Medicine}}

\affil[10]{\orgname{Shenzhen University}}

\affil[11]{\orgname{Tongji University}}
\affil[12]{\orgname{Shanghai Innovation Institute}}
\affil[13]{\orgname{The Chinese University of Hong Kong}}

\abstract{Inverse folding uses a target biomolecular structure to design sequences that can fold into it. In complexes, sequence design also needs to account for interactions between components. Here we present ComplexMPNN, a unified model for protein, RNA and DNA inverse folding. Its hierarchical encoder integrates structural and chemical information across the complex, and its coupled flow decoder refines sequences at selected positions. It can design individual chains or multiple components together and complete partially specified sequences. Across monomer and complex benchmarks, ComplexMPNN improves sequence recovery and refolding performance. Context analyses show that its predictions respond to partner sequences and local chemistry. Experimental tests identified rhodopsin designs with pigmentation indicating successful expression and zinc-finger designs with DNA-binding activity. By allowing interacting proteins and nucleic acids to be designed together, ComplexMPNN provides a basis for developing new protein--RNA and protein--DNA recognition pairs. Such pairs could support synthetic gene circuits in which individual regulators recognize distinct target sequences, allowing different genes to be controlled separately.}


\maketitle

\begin{mainfigure}
    \centering
    \includegraphics[width=\linewidth]{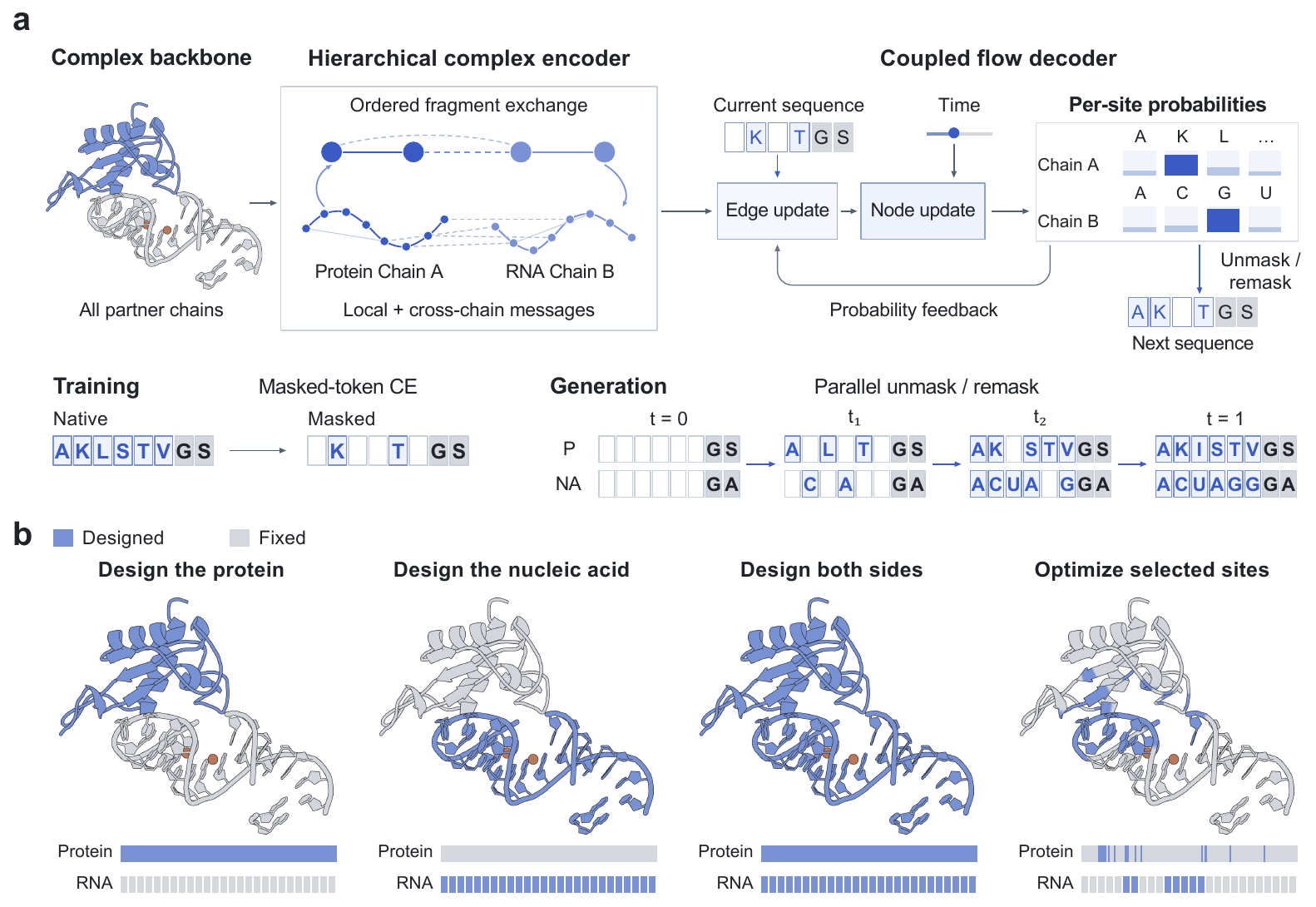}
    \caption{\textbf{Sequence design across biomolecular complexes.}
    \textbf{a}, A hierarchical encoder represents residue contacts, chain fragments and ligand and metal-ion context. A coupled flow decoder combines this representation with the current sequence and flow time $t$ to predict amino-acid or nucleotide probabilities. Flow time runs from $t=0$, when all designable positions are masked, to $t=1$, when their sequences are complete. During training, the model predicts the native residues at masked positions. During generation, predicted probabilities guide parallel sequence updates and provide feedback for the next step; remasking allows earlier choices to be revised. Gray positions remain fixed, and empty boxes indicate masked positions. CE, cross-entropy; P, protein; NA, nucleic acid.
    \textbf{b}, The molecular views in \textbf{a} and \textbf{b} show human SRP19 bound to helix 6 of SRP RNA (PDB 1JID). Design masks select the protein, RNA, both chains or individual sites in this complex. Blue marks designable positions and gray marks fixed positions. Bars show the mask along each chain; orange spheres mark two magnesium ions included as context.}
    \label{fig:teaser}
\end{mainfigure}

\section{Introduction}\label{sec1}

Proteins, RNA and DNA carry out many of their functions as parts of molecular complexes. The amino-acid and nucleotide sequences of these complexes determine both how each component folds and how it interacts with neighboring molecules. Protein--nucleic-acid recognition and cofactor binding depend on the geometry and chemistry of these interactions~\citep{gainza2020deciphering}. Inverse folding seeks sequences that fold into a specified backbone structure and is a central step in molecular design~\citep{huang2016coming,watson2023novo,kortemme2024novo}. Advances in the design of protein binders and antibodies~\citep{pacesa2025one,bennett2025atomically} and in complex structure prediction~\citep{Alphafold3,RoseTTAFoldAll-Atom} have broadened the range of complexes available for design. These advances create a need for sequence-design methods that account for interactions among proteins, nucleic acids and cofactors within the same complex.

Inverse-folding methods have progressively expanded the molecular information used for sequence design. ProteinMPNN and PiFold generate protein sequences from backbone geometry~\citep{ProteinMPNN,gao2022pifold}, while RDesign, RhoDesign and gRNAde extend structure-conditioned sequence design to RNA~\citep{RDesign,rhodesign,grnade}. LigandMPNN incorporates surrounding atoms from nucleic acids, small molecules and metals into protein design~\citep{dauparas2025atomic}. NA-MPNN represents proteins, RNA and DNA in a shared graph and has been applied to RNA design and prediction of DNA-binding specificity~\citep{kubaney2025rna}. These advances motivate a unified approach in which proteins and nucleic acids can each serve as design targets and provide molecular context for their partners.

Changes to either partner's sequence can affect recognition at protein--protein or protein--nucleic-acid interfaces, the regions where the two molecules contact one another. Synthetic zinc-finger regulators and their DNA recognition sites illustrate the value of matched protein--nucleic-acid pairs for independently controlled gene circuits~\citep{li2022syntheticcircuits}. Experimental coevolution of RNA-binding proteins and their RNA partners has also produced new selective interactions~\citep{fukunaga2022orthogonal}, with structures revealing how changes in both molecules contribute to recognition~\citep{fukunaga2025coevolved}.

Here we present \textbf{ComplexMPNN}, a unified inverse-folding model for protein, RNA and DNA sequence design in biomolecular complexes (Fig.~\ref{fig:teaser}). Its hierarchical graph neural network combines local residue contacts with interactions between chain fragments, allowing each residue to use structural information from its own chain and neighboring partners. Ligand atoms and metal ions provide additional chemical context. For sequence generation, ComplexMPNN uses a coupled discrete flow decoder to update designable positions in parallel and revise earlier choices as neighboring sequences change~\citep{gat2024discrete,nisonoff2025unlocking,yi2025allatom}. When multiple chains are designed together, each chain's current sequence informs updates to its partners. The same model can generate selected protein or nucleic-acid sequences, jointly design multiple chains, or complete partially specified sequences.

We curated a dataset to support training and evaluation across protein, RNA, DNA and complex design under a consistent data-splitting protocol. We compare ComplexMPNN with existing inverse-folding methods across monomer and complex design benchmarks. On individual chains, our shared model is competitive with specialized approaches, with gains in both sequence recovery and refolding for proteins. In protein--protein complexes, it increases recovery and modestly improves refolding performance. With nucleic-acid partners, it generates proteins that refold more accurately than LigandMPNN designs, at comparable sequence recovery. Context controls show that protein sequence preferences depend on partner location and nucleotide identity and respond to cofactor chemistry.

We tested microbial rhodopsin designs for pigment formation and zinc-finger designs for DNA binding. Rhodopsin designs with substantial sequence differences from their templates produced pigmentation after expression in the presence of retinal. Zinc-finger proteins designed with their DNA partner and structural zinc ions as context were expressed and purified, and selected designs bound the target DNA in electrophoretic mobility shift assays. These experiments connect sequence redesign to pigment formation and protein--DNA binding, two molecular properties that depend on interactions with the surrounding environment.

\section{Results}

\subsection{Model and evaluation}
\label{sec:overview}

At an interface, sequence choices depend on both the contacting residues and the surrounding structure of the interacting chains. ComplexMPNN therefore represents contacts within and between chains in a shared residue graph and uses a hierarchical encoder to exchange information at the residue and fragment levels (Fig.~\ref{fig:teaser}a). Residue messages describe individual contacts, while chain fragments provide information from consecutive residues around those contacts. Nearby ligand atoms and metal ions contribute their element identities and distances to the initial residue representation, allowing subsequent message passing to carry this chemical context through the complex. A design mask specifies which positions are redesigned; the sequence at all other positions remains fixed and provides context. In a protein--RNA complex, the mask can select positions in the protein, the RNA or both (Fig.~\ref{fig:teaser}b).

When several positions are designed together, the amino acid or nucleotide chosen at one position becomes part of the context for predicting its neighbors, including those on partner chains. Autoregressive methods such as ProteinMPNN assign amino acids one position at a time and keep earlier choices fixed during generation~\citep{ProteinMPNN}. ComplexMPNN uses a coupled flow decoder to update designable positions in parallel and revise earlier choices as neighboring sequences change. Generation starts with all designable positions masked. At each generation step, a sequence-conditioned GNN combines the encoded complex with sequences at fixed positions and the current sequences at designable positions. The predicted amino-acid or nucleotide probabilities guide parallel sequence updates and provide feedback for the next step. At each step except the last, positions with assigned amino acids or nucleotides can be randomly masked again and resampled in later steps. The final step fills all remaining masked positions without further remasking. The decoder is trained to predict native amino acids and nucleotides from partially masked sequences. Positions outside the design mask remain unchanged throughout generation.

We curated a dataset called FineBio-Inv to train and evaluate a shared model across protein, RNA, DNA and complex design under a common data-splitting protocol. This provides a consistent basis for comparing the unified and modality-specific models. The dataset contains 145,494 structures, with training and test sets separated by deposition date and sequence homology clusters (Methods). We also evaluate protein design on the protein--nucleic-acid test set introduced with LigandMPNN.

Sequence recovery measures the fraction of designed positions that match the native amino acid or nucleotide; macro-F1 gives equal weight to the evaluated amino-acid or nucleotide classes. We evaluate refolding with AlphaFold3~\citep{Alphafold3}, which predicts structures from the designed sequences. We then compare these predictions with the target structures using TM-score~\citep{zhang2004scoring} and root-mean-square deviation (RMSD). Each comparison uses the same targets and refolding settings for all methods.

We used 50 flow steps for the main benchmarks; additional steps did not consistently improve refolding TM-scores in our protein--protein complex comparison (Extended Data Table~\ref{tab:component_ablation}b).

\subsection{Monomer inverse folding}
\label{sec:monomer}
\label{sec2}

We first evaluated sequence recovery and refolding performance on individual protein, RNA and DNA chains, comparing ComplexMPNN with existing inverse-folding methods (Fig.~\ref{fig:monomer_performance}). We also compared the unified model with versions trained separately on protein, RNA or DNA data to assess how the training data affect performance.

\begin{mainfigure}
    \centering
    \includegraphics[width=\linewidth]{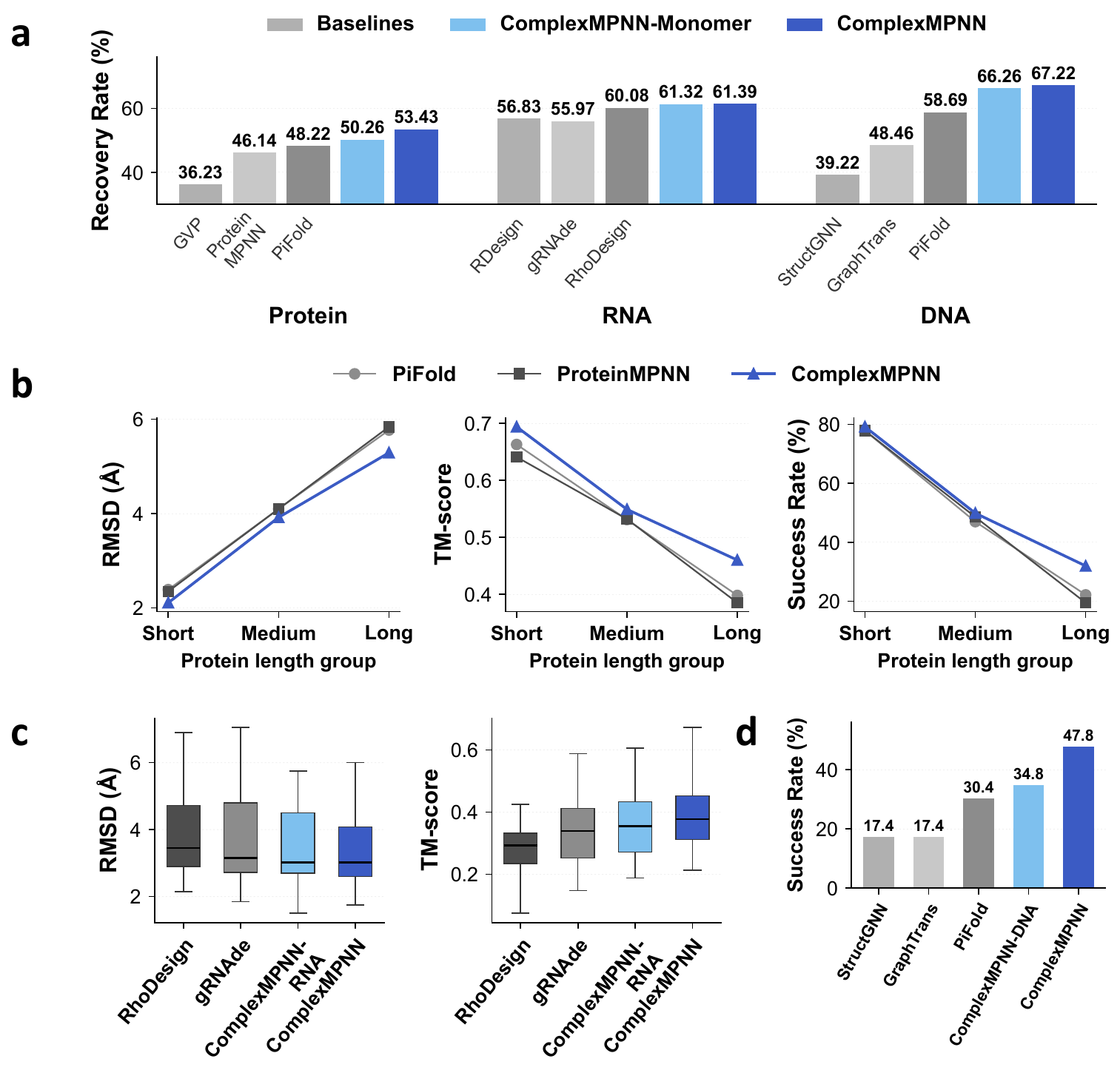}
    \caption{\textbf{Monomer sequence design.}
    \textbf{a}, Sequence recovery on the protein ($n=1{,}340$), RNA ($n=54$) and DNA ($n=23$) monomer benchmarks. In \textbf{a}, ComplexMPNN-Monomer groups the models trained separately on protein monomers, RNA chains and DNA chains; the latter two are called ComplexMPNN-RNA and ComplexMPNN-DNA in the text. %
    \textbf{b}, Root-mean-square deviation (RMSD), TM-score and refolding success rate for protein designs in three length groups: Short ($L<100$, $n=77$), Medium ($100\leq L<300$, $n=553$) and Long ($300\leq L\leq1000$, $n=710$), where $L$ is the number of residues. The success rate is the percentage of designs with TM-score $>0.5$.
    \textbf{c}, RMSD and TM-score distributions for RNA designs. Boxes show the interquartile range, with medians marked by center lines.
    \textbf{d}, Refolding success rates for DNA designs. A design is counted as successful when both TM-score $>0.3$ and RMSD $<3$~\AA{}.
    Refolding is evaluated by comparing structures predicted by AlphaFold3 from the designed sequences with the target structures.}
    \label{fig:monomer_performance}
\end{mainfigure}

\paragraph{Protein design.}
ComplexMPNN achieved higher sequence recovery than PiFold, ProteinMPNN and the other protein-specific methods across all three length groups (Fig.~\ref{fig:monomer_performance}a; Extended Data Table~\ref{tab:protein_seq}). We counted a protein design as successful if its AlphaFold3 prediction had TM-score $>0.5$ against the target structure. Refolding success decreased with protein length across methods. For long proteins, the refolding success rate was 32.0\% for ComplexMPNN and 22.2\% for PiFold (Fig.~\ref{fig:monomer_performance}b; Extended Data Table~\ref{tab:prot_structure}).

To examine how the training data affected protein design, we compared ComplexMPNN trained on the complete FineBio-Inv dataset to a version trained exclusively on protein monomers (ComplexMPNN-Monomer). ComplexMPNN-Monomer achieved higher sequence recovery than PiFold. Training on the complete FineBio-Inv dataset further improved recovery across all three length groups and refolding on long proteins (Extended Data Tables~\ref{tab:protein_seq} and~\ref{tab:prot_structure}). These results show that training on the complete FineBio-Inv dataset can improve protein monomer design.

\paragraph{RNA design.}
On RNA monomers, ComplexMPNN achieved higher overall sequence recovery than RDesign, gRNAde and RhoDesign, with lower RMSD and higher TM-scores after refolding (Fig.~\ref{fig:monomer_performance}a,c).
To examine the effect of the training data, we compared ComplexMPNN trained on the complete FineBio-Inv dataset with ComplexMPNN-RNA, which was trained on RNA data alone. Training on the complete dataset improved sequence recovery on short and medium RNAs and produced designs with lower RMSD and higher TM-scores overall (Extended Data Tables~\ref{tab:rna_seq} and~\ref{tab:rna_structure}). On long RNAs, it also increased the refolding success rate (Extended Data Table~\ref{tab:rna_structure}).

NA-MPNN's design training set contains 12,930 nucleic-acid-containing PDB entries, compared with 2,316 in the ComplexMPNN training set (Methods). ComplexMPNN and NA-MPNN~\citep{kubaney2025rna} had similar sequence recovery, TM-scores and RMSD on RNA structures absent from both models' training and validation sets (Extended Data Table~\ref{tab:na_mpnn_leakage}a). NA-MPNN had higher recovery on structures included in its training set.

\paragraph{DNA design.}
On DNA monomers, ComplexMPNN achieved higher sequence recovery and a higher refolding success rate than StructGNN, GraphTrans and PiFold (Fig.~\ref{fig:monomer_performance}a,d).
Compared to ComplexMPNN-DNA, a model trained only on DNA chains, ComplexMPNN achieved similar sequence recovery but better refolding (Extended Data Tables~\ref{tab:dna_seq} and~\ref{tab:dna_structure}).

\paragraph{RNA--DNA transfer.}
\label{sec:na-transfer}
RNA and DNA both have sugar--phosphate backbones, and base pairing and stacking contribute to their three-dimensional structures. These shared features suggest that learning to design one nucleic-acid type could help with designing the other. Such transfer could make better use of the relatively small RNA and DNA training sets in FineBio-Inv. We tested whether pretraining on RNA improves DNA design and whether pretraining on DNA improves RNA design. In each direction, ComplexMPNN was pretrained for 50 epochs and then trained on the other nucleic-acid type for 50 epochs. For each design task, we compared this model with ComplexMPNN trained from scratch on the corresponding DNA or RNA dataset for 100 epochs. Pretraining improved sequence recovery and refolding performance in both directions (Fig.~\ref{fig:molecular_context}b). These results support a unified model in which RNA and DNA structures contribute to sequence design for both molecular types.

\subsection{Complex inverse folding}
\label{sec4}

The monomer benchmarks presented above assess sequence design for individual chains. In complexes, the model must also account for contacts among chains and, when a partner sequence is fixed, use that sequence as context. For protein--protein complexes, we designed all protein chains together. For protein--nucleic-acid complexes, we evaluated protein design with the nucleic acids fixed and nucleic-acid design with the proteins fixed.

\paragraph{Protein--protein complexes.}
We compared ComplexMPNN with ProteinMPNN retrained on the protein chains from all protein-containing structures in the FineBio-Inv training set. ComplexMPNN achieved sequence recovery approximately 3 percentage points higher than ProteinMPNN (Fig.~\ref{fig:complex}a). ComplexMPNN designs also showed modest improvements in TM-score and RMSD after AlphaFold3 refolding (Fig.~\ref{fig:complex}b,c). AlphaFold3 does not always reproduce the experimental fold even when given the native sequence. We therefore repeated our model evaluation, this time limiting our attention to chains whose native-sequence predictions had TM-score $\geq0.5$ against the experimental structures~\citep{xu2010significant}. On these chains, ComplexMPNN designs again had higher TM-scores and lower RMSD than ProteinMPNN designs (Fig.~\ref{fig:complex}b,c). These results show that ComplexMPNN improves sequence recovery and refolding when the protein chains of a complex are designed together.

\begin{mainfigure}
    \centering
    \includegraphics[width=0.975\linewidth]{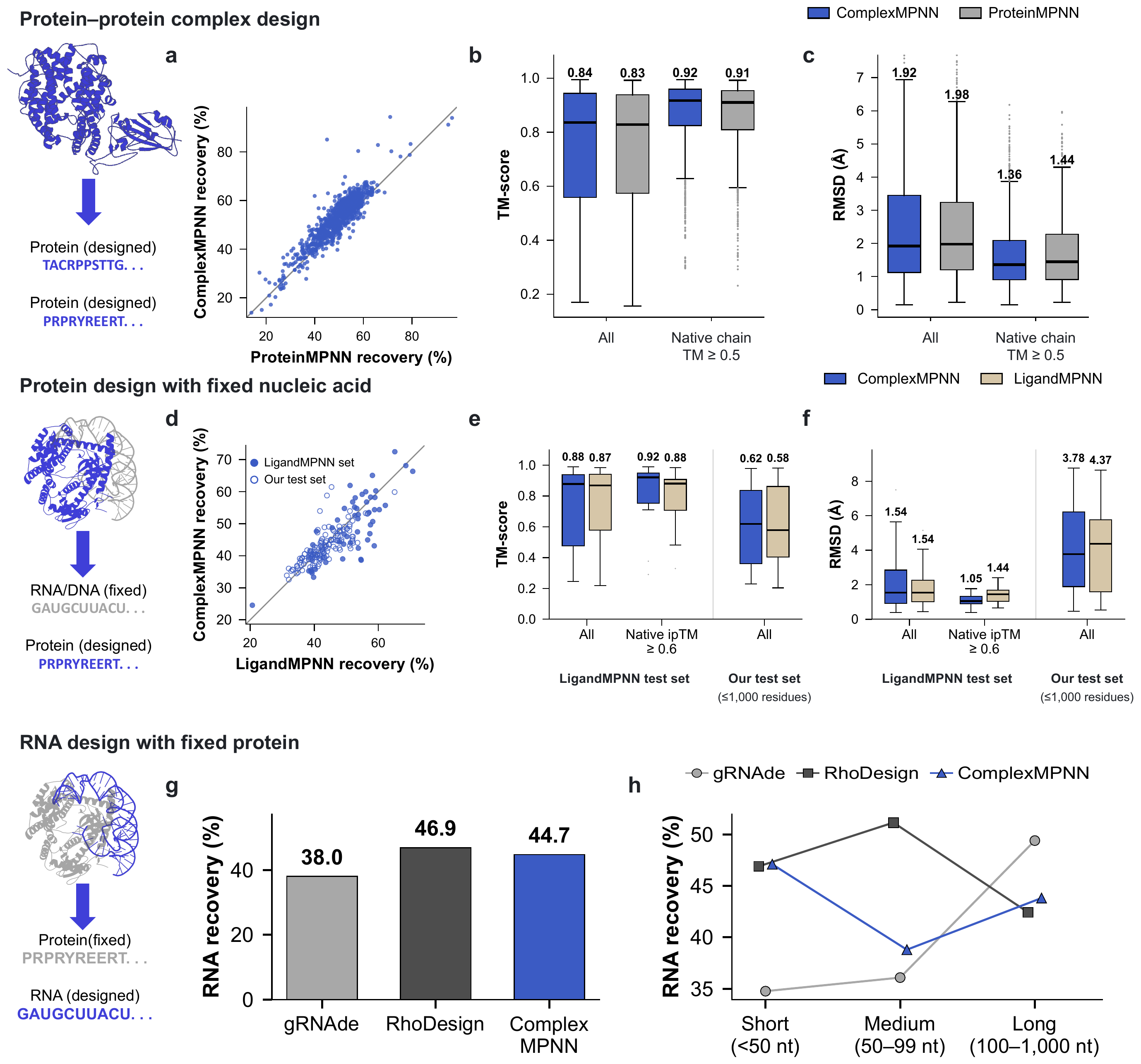}
    \caption{\textbf{Sequence design in biomolecular complexes.}
    \textbf{a--c}, Sequence recovery (\textbf{a}), TM-score (\textbf{b}) and RMSD (\textbf{c}) for joint design of all protein chains in protein--protein complexes. ProteinMPNN was retrained on protein chains from the FineBio-Inv training set. Each point in \textbf{a} represents one complex. We report structural metrics for all evaluated chains and for the subset whose native-sequence AlphaFold3 predictions have a TM-score $\geq0.5$.
    \textbf{d--f}, Sequence recovery (\textbf{d}), TM-score (\textbf{e}) and RMSD (\textbf{f}) for protein design with fixed nucleic acids, compared with LigandMPNN. Circles in \textbf{d} denote the LigandMPNN (filled) and FineBio-Inv (open) test sets. In \textbf{e} and \textbf{f}, FineBio-Inv complexes contain at most 1,000 residues. We show the full LigandMPNN set and the subset with native-sequence AlphaFold3 ipTM $\geq0.6$.
    \textbf{g}, \textbf{h}, Mean RNA sequence recovery with fixed protein partners, overall (\textbf{g}) and by chain length (\textbf{h}). ComplexMPNN uses the protein--RNA complex. RhoDesign and gRNAde use the RNA structure alone. Markers in \textbf{h} are offset horizontally for clarity.
    In \textbf{b}, \textbf{c}, \textbf{e} and \textbf{f}, each protein chain is aligned independently to its target. Diagonals in \textbf{a} and \textbf{d} indicate equal recovery. Boxes span the interquartile range. Center lines and numbers show medians. Whiskers extend to the most extreme observations within 1.5 interquartile ranges of the box edges. Dots denote outliers.}
    \label{fig:complex}
\end{mainfigure}

\paragraph{Protein design with fixed nucleic acids.}
\label{sec:complex-na}
We next compared ComplexMPNN with LigandMPNN for protein design with fixed RNA or DNA partners. ComplexMPNN uses the full complex structure and the fixed nucleotide sequences; LigandMPNN uses the protein backbone and surrounding nucleic-acid atoms. We used protein--nucleic-acid complexes from the FineBio-Inv test set and the test set introduced with LigandMPNN. The two models achieved comparable sequence recovery on both test sets (Fig.~\ref{fig:complex}d). The main advantage of ComplexMPNN was in refolding: its designs had higher TM-scores on both test sets (Fig.~\ref{fig:complex}e). RMSD was also lower on the FineBio-Inv structural subset and similar between the methods on the full LigandMPNN benchmark (Fig.~\ref{fig:complex}f).

We also compared refolding on targets with higher predicted interface confidence. For this analysis, we selected complexes from the LigandMPNN benchmark whose AlphaFold3 predictions from native sequences had an interface predicted TM-score (ipTM) $\geq0.6$~\citep{Alphafold3,EBIAlphaFoldConfidence}. In this subset, ComplexMPNN designs had higher TM-scores and lower RMSD than LigandMPNN designs. Median RMSD was 1.05~\AA{} for ComplexMPNN and 1.44~\AA{} for LigandMPNN (Fig.~\ref{fig:complex}e,f). Together, these results show that ComplexMPNN improves protein refolding in nucleic-acid complexes while maintaining sequence recovery levels comparable to LigandMPNN.

\paragraph{Nucleic-acid design with fixed proteins.}
We next designed RNA and DNA sequences with the protein partners fixed. For RNA design, ComplexMPNN uses the protein--RNA complex, whereas RhoDesign and gRNAde use the RNA structure alone. ComplexMPNN achieved the highest recovery on short RNAs and ranked second to gRNAde on long RNAs. RhoDesign, trained on a substantially larger set of RNA structures~\citep{rhodesign}, achieved higher recovery on medium-length RNAs and overall (Fig.~\ref{fig:complex}g,h and Extended Data Table~\ref{tab:na_design_final_split}).

We also compared ComplexMPNN with NA-MPNN, which uses the protein partner as context for nucleic-acid design. On complexes absent from both models' training and validation sets, the two methods had similar overall sequence recovery. ComplexMPNN had higher recovery for DNA, while NA-MPNN had higher recovery for RNA (Extended Data Table~\ref{tab:na_mpnn_complex}b).

\paragraph{Molecular context shapes interface sequence preferences.}
\label{sec:context-ablation}

To test how nucleic-acid partners influence protein sequence design, we removed the partner while keeping the protein backbone and model weights fixed. Recovery decreased most at residues closest to the partner in the original complex, with smaller effects farther from the interface (Fig.~\ref{fig:molecular_context}a).

Removing the nucleic-acid partner changes both structural and sequence information. To test the contribution of the partner sequence, we shuffled nucleotide identities within each chain while keeping its base composition and the complex coordinates fixed. Recovery with the native partner sequence was higher by 2.9 percentage points within 3~\AA{} of the nucleic acid and by 1.2 percentage points across the 5~\AA{} interface, with little change at greater distances (Fig.~\ref{fig:molecular_context}a). This local effect shows that nucleotide identities at the interface influence the model's protein sequence predictions.

We next examined how nucleic-acid context changes amino-acid preferences at the protein interface. We masked all protein positions and calculated the predicted amino-acid composition from the model's probabilities at interface residues within 10~\AA{} of the nucleic-acid partner. The predicted composition contained more Arg and Lys amino acids and fewer Asp and Glu amino acids when the partner was present than when it was removed (Fig.~\ref{fig:molecular_context}d). We quantified this preference as the fraction of basic residues (Arg+Lys) minus the fraction of acidic residues (Asp+Glu). The predicted difference was closer to the value in native interface sequences when the nucleic-acid partner was present than when it was removed (Fig.~\ref{fig:molecular_context}e). This preference for basic residues is consistent with favorable electrostatic interactions with the negatively charged nucleic-acid backbone. Positions farther from the interface changed much less (Fig.~\ref{fig:molecular_context}e; Extended Data Table~\ref{si:tab:iface_chem}).

\begin{samepage}
We compared predictions with the identity of each metal ion either specified or masked, keeping all atomic coordinates fixed. When the ion type was known, the model predicted, on average, a higher combined proportion of Asp and Glu near magnesium ions and a higher combined proportion of His and Cys near zinc ions (Fig.~\ref{fig:molecular_context}c; Extended Data Table~\ref{si:tab:metal_coord}). These responses are consistent with the preference of magnesium for oxygen donors and the frequent coordination of zinc by His and Cys~\citep{harding2004architecture}. Together, these analyses show that ComplexMPNN uses partner location, nucleotide identity and cofactor chemistry to shape local sequence preferences.\par
\end{samepage}

\begin{mainfigure}
    \centering
    \includegraphics[width=\linewidth]{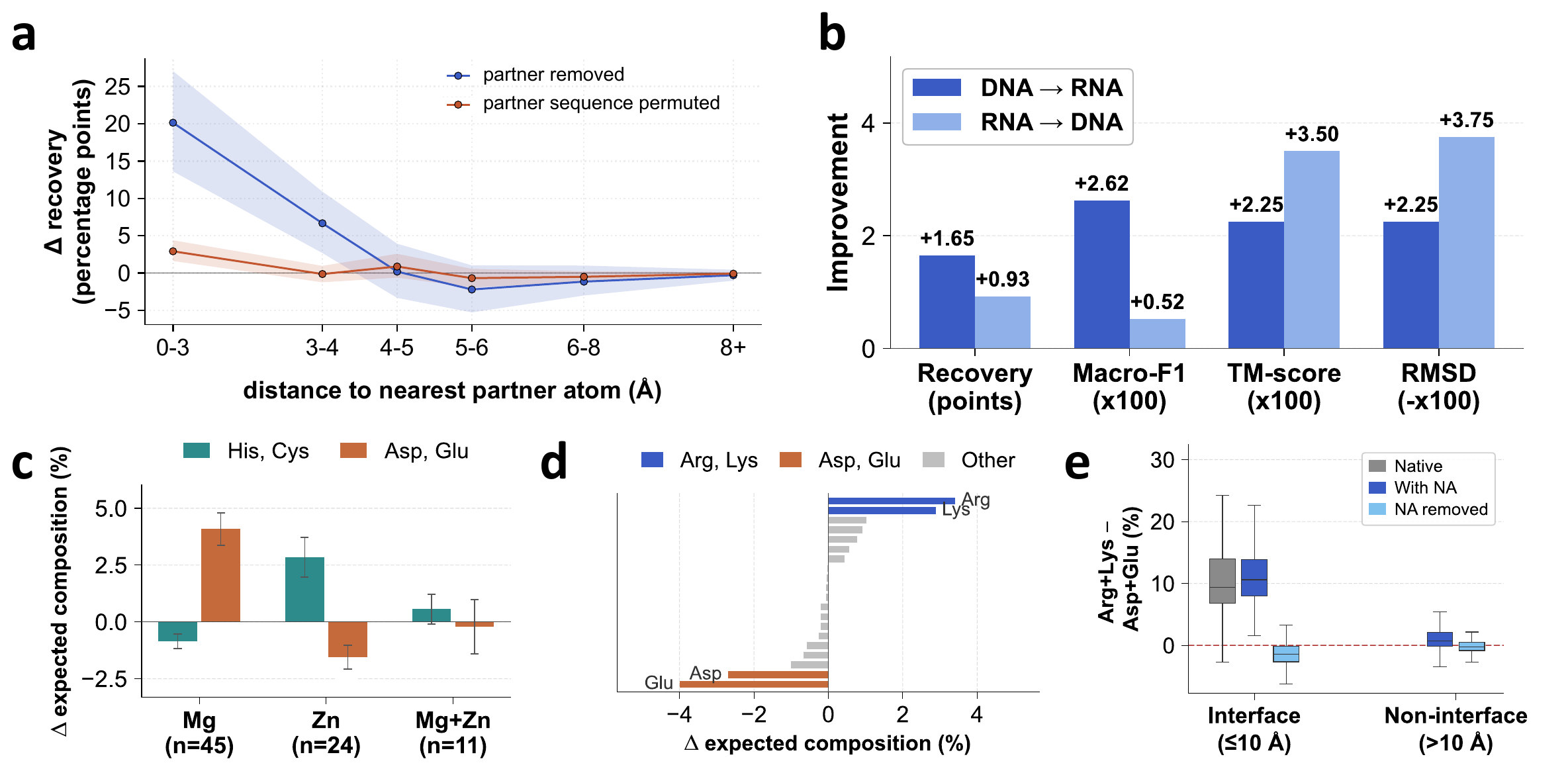}
    \caption{\textbf{Effects of molecular context and pretraining on sequence design.}
    \textbf{a}, Protein recovery with native partners minus recovery after partner removal (blue) or sequence permutation (orange), grouped by minimum distance to a partner atom. Permutation results average three within-chain shuffles at fixed coordinates. Shading shows 95\% bootstrap confidence intervals across 57 LigandMPNN test complexes.
    \textbf{b}, Pretraining gains over training on the target nucleic-acid type alone, averaged over three sampling seeds with fixed weights. Recovery differences are percentage points; macro-F1, TM-score and negated RMSD differences are multiplied by 100.
    \textbf{c}, Changes in His+Cys and Asp+Glu composition near metals, calculated as composition with metal identities provided minus that with identities masked. Bars show means $\pm$ standard error ($n=45$ Mg, 24 Zn and 11 Mg+Zn complexes).
    \textbf{d}, \textbf{e}, Composition in 159 FineBio-Inv protein--nucleic-acid test complexes. \textbf{d}, Interface composition with partners present minus that with partners removed. \textbf{e}, Basic (Arg+Lys) minus acidic (Asp+Glu) fractions at interface ($\leq10$~\AA{}) and non-interface ($>10$~\AA{}) positions, with partners present or removed. Native values are shown for interface positions only. Boxes show interquartile ranges, center lines show medians and whiskers extend to the most extreme values within 1.5 interquartile ranges; outliers are not shown.
    In \textbf{c}--\textbf{e}, predictions use amino-acid probabilities with all protein positions masked; native compositions use observed residues. Changes in \textbf{c} and \textbf{d} are percentage points.}
    \label{fig:molecular_context}
\end{mainfigure}

\subsection{Experimental validation}
\label{sec:wetlab}

We tested whether redesigned proteins retained experimentally observable properties: pigmentation after rhodopsin expression in the presence of retinal, and DNA binding by ZIF268-derived zinc fingers. The zinc-finger designs included the DNA duplex and structural zinc ions as model inputs.

\subsubsection{Experimental screening of microbial rhodopsin designs}
\label{sec:wetlab-rhodopsin}

Microbial rhodopsins combine a conserved membrane fold with a retinal-binding pocket, providing a test of whether redesign preserves the features needed for chromophore incorporation~\citep{nagata2021rhodopsins,ernst2014microbial,govorunova2017microbial}. Their pigmentation allows designs to be screened visually after expression in \textit{Escherichia coli} cultures containing retinal. We selected 20 designs derived from five template rhodopsins for expression after filtering for refolding confidence, transmembrane topology and conserved sequence features (Fig.~\ref{fig:rhodopsin}a; Methods).

\begin{mainfigure}
    \centering
    \includegraphics[width=\linewidth]{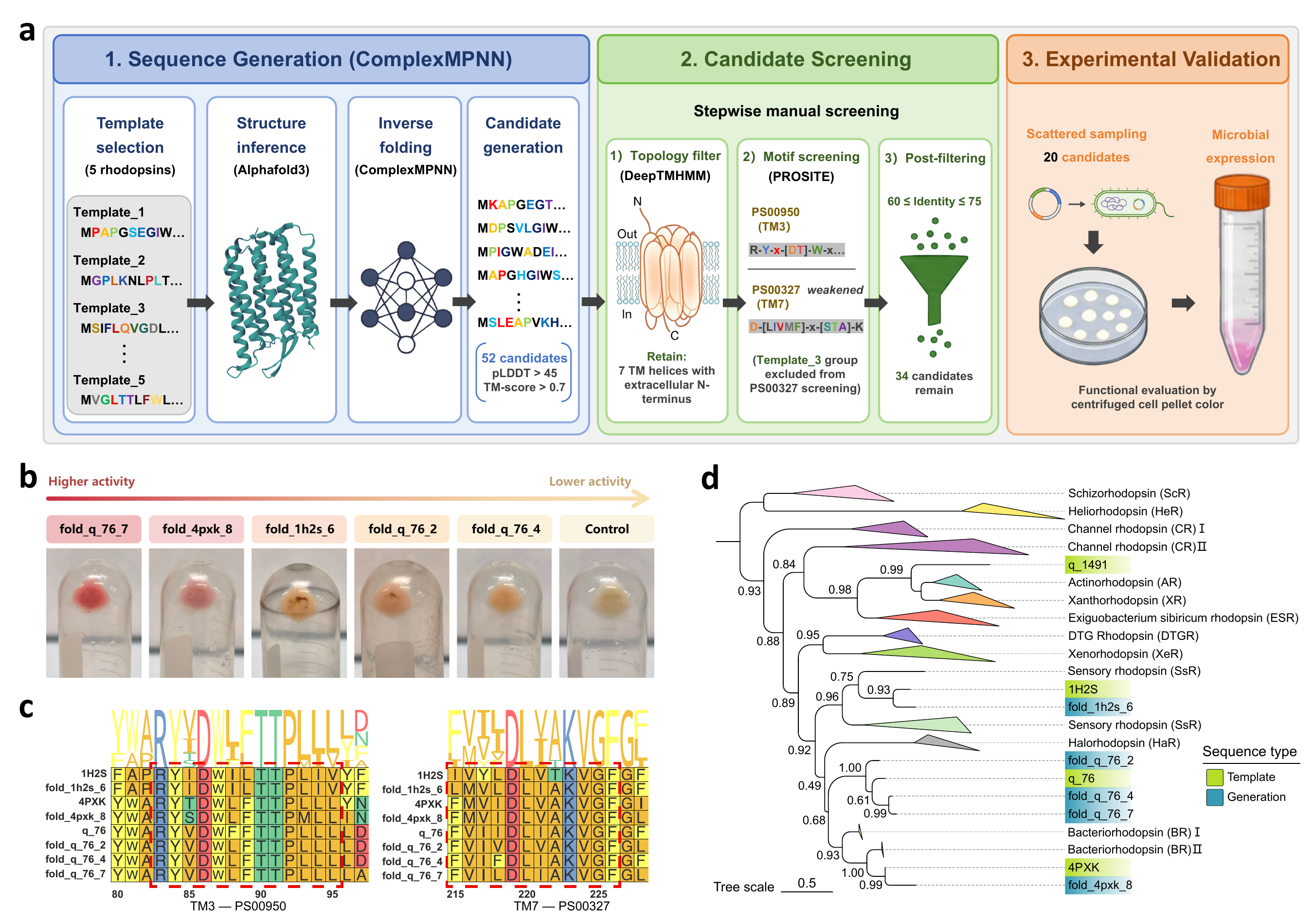}
    \caption{\textbf{Experimental workflow and validation of ComplexMPNN-generated microbial rhodopsins.}
    \textbf{a}, Workflow for microbial rhodopsin design, candidate screening and experimental validation.
    \textbf{b}, Cell pellets of \textit{Escherichia coli} expressing five rhodopsin candidate sequences selected from the 20 experimentally tested constructs, together with the empty-vector control. These five samples display distinct magenta-to-orange pellets relative to the control, indicating successful rhodopsin expression. Supplementary Data~2 identifies all 20 tested constructs and the five designs with visibly pigmented pellets. Photographs of all tested constructs and the empty-vector control are provided as Source Data for Fig.~\ref{fig:rhodopsin}b.
    \textbf{c}, Local multiple-sequence alignment of the five positive rhodopsin candidates and their corresponding template sequences in the third and seventh transmembrane helices. Red dashed boxes indicate the conserved motif regions defined by PROSITE PS00950 and PS00327.
    \textbf{d}, Approximate maximum-likelihood phylogenetic tree of 59 reference sequences, 5 templates and 5 designs. Triangles represent collapsed clades. SH-like local support values are shown at branch nodes. Rhodopsin experiments were repeated three times using independent samples, with consistent pigmentation results.}
    \label{fig:rhodopsin}
\end{mainfigure}

Five of the 20 designs produced distinctly pigmented pellets relative to the empty-vector control, indicating successful rhodopsin expression (Fig.~\ref{fig:rhodopsin}b). These designs came from three templates and shared 69--74\% global sequence identity with their templates, showing that pigmentation was retained across substantial sequence changes. The positive designs preserved the retinal-binding lysine and the conserved motif in the third transmembrane helix, while varying at other positions in the seventh helix (Fig.~\ref{fig:rhodopsin}c). They also clustered near their templates in the phylogenetic analysis (Fig.~\ref{fig:rhodopsin}d).

\clearpage
\subsubsection{Zinc-finger proteins retain DNA-binding activity}
\label{sec:wetlab-zincfinger}

The ZIF268--DNA complex provides a test of molecular recognition in the presence of both a polymer partner and a metal cofactor. Its three C2H2 zinc fingers engage the DNA major groove, with zinc stabilizing each finger~\citep{christy1989dna,elroderickson1996zif268,elroderickson1998highresolution}. This system has also supported experimental selection of altered DNA-binding specificities~\citep{rebar1994zinc,jamieson1994invitro}. We redesigned the protein while holding the DNA duplex and zinc ions fixed, then selected four candidates for experimental testing (Methods). All four designs were expressed and purified for electrophoretic mobility shift assays (EMSA; Fig.~\ref{fig:zincfinger}a--d).

\begin{mainfigure}
    \centering
    \includegraphics[width=\linewidth]{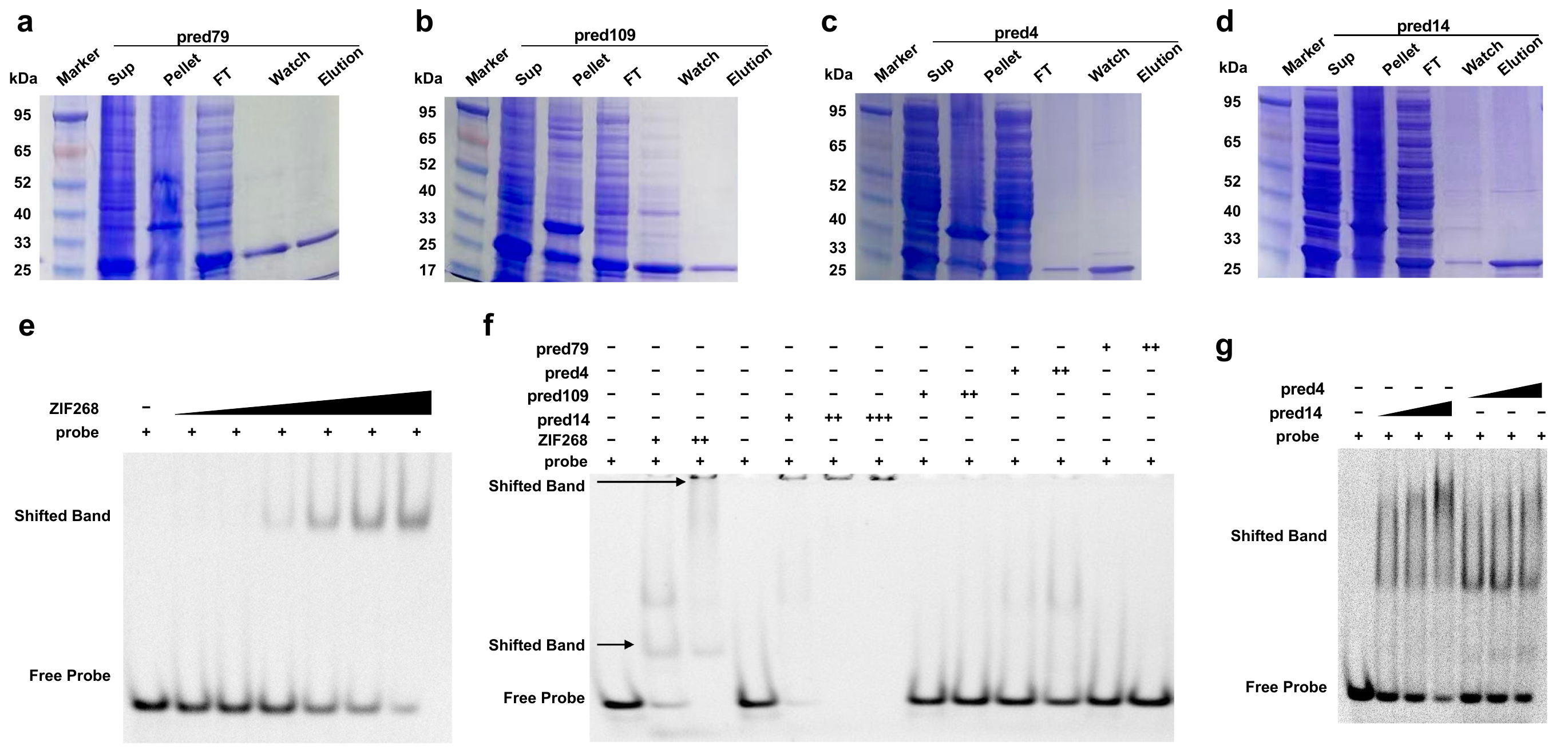}
    \caption{\textbf{Purification and EMSA validation of ComplexMPNN-designed ZIF268-derived DNA-binding proteins.}
    \textbf{a--d}, SDS-PAGE analysis of the purification of four designed zinc-finger proteins: \texttt{pred79} (\textbf{a}), \texttt{pred109} (\textbf{b}), \texttt{pred4} (\textbf{c}) and \texttt{pred14} (\textbf{d}). Sup, supernatant; FT, flow-through.
    \textbf{e}, DNA binding by native ZIF268, used as a positive control. ZIF268 was incubated with 100~ng DNA probe at 1, 2.5, 5, 10, 15 and 20~$\mu$M; a clear shifted band was observed from 5~$\mu$M.
    \textbf{f}, Initial EMSA screening of the four purified designs with 100~ng target DNA probe. Protein concentrations are indicated above the lanes: $+$, 5~$\mu$M; $++$, 15~$\mu$M; $+++$, 30~$\mu$M. Detectable mobility-shifted bands were observed for \texttt{pred14} and \texttt{pred4}, whereas \texttt{pred109} and \texttt{pred79} showed no obvious DNA-binding signal.
    \textbf{g}, EMSA of the two positive designs at additional protein concentrations: 1, 2.5 and 5~$\mu$M for \texttt{pred14}, and 30, 40 and 45~$\mu$M for \texttt{pred4}. Shifted protein--DNA complexes and free DNA probes are labeled. Experiments were repeated three times using independent samples, with consistent results. Full SDS-PAGE and EMSA images are provided in Supplementary Figs.~1 and~2.}
    \label{fig:zincfinger}
\end{mainfigure}

Native ZIF268 bound the target DNA probe and served as the positive control (Fig.~\ref{fig:zincfinger}e). Two of the four designs also produced detectable mobility-shifted bands with the same probe: \texttt{pred14} and \texttt{pred4} (Fig.~\ref{fig:zincfinger}f). Separate titrations resolved the protein--DNA complexes alongside free probe (Fig.~\ref{fig:zincfinger}g).

\section{Discussion}
\label{sec:discussion}

ComplexMPNN treats protein, RNA and DNA sequences as designable components of a specified complex. The same model can redesign one partner while keeping the others fixed, or update selected positions across several partners together. Retained ligand atoms and metal ions provide additional chemical context. The monomer comparisons show that training on the complete FineBio-Inv dataset can improve sequence recovery and refolding, with benefits that depend on the molecular type and metric. For protein design, the additional training data include protein complexes as well as nucleic acids. The RNA--DNA pretraining experiments also show that training on one nucleic-acid type can improve design of the other.

For protein design with fixed nucleic-acid partners, ComplexMPNN and LigandMPNN achieved comparable sequence recovery. The protein structures predicted from ComplexMPNN designs had higher TM-scores against the targets.
Sequence recovery alone therefore did not reflect this difference in structural agreement.

Removing the nucleic-acid partner reduced protein sequence recovery most strongly near the interface. Shuffling nucleotide identities within each partner chain also reduced recovery near the interface, while leaving coordinates and base composition unchanged. This shows that partner sequence information contributes to local protein sequence predictions. The enrichment of basic residues at nucleic-acid interfaces and the distinct preferences around magnesium and zinc show that the model also responds to the local chemical environment. Together, these controls show that ComplexMPNN uses information from molecular partners to guide sequence design for a given protein backbone.

The experimental tests complement the computational benchmarks by assessing expression and DNA-binding activity in redesigned proteins. Rhodopsin designs with substantial sequence differences from their templates produced pigmented cell pellets, indicating successful rhodopsin expression. Two zinc-finger designs generated with the DNA duplex and structural zinc ions as context retained detectable binding to the target DNA. Quantitative measurements of rhodopsin activity, DNA-binding affinity and recognition specificity would allow comparisons with the native proteins and guide further optimization.

When both DNA strands are designed, ComplexMPNN does not explicitly enforce Watson--Crick complementarity. DNA mismatches can alter local conformation and protein binding, with some increasing transcription-factor affinity~\citep{afek2020mismatches}. For applications requiring a canonical duplex, an optional constraint could be added during sampling to enforce A--T or G--C pairing at specified positions.

Joint design allows protein and nucleic-acid sequences at an interface to be explored together within a specified complex structure. Each partner's current sequence informs updates to the other during generation. Design masks can restrict changes to selected interface residues while keeping the rest of the sequences fixed. Experimental validation has so far focused on protein redesign. Jointly designed protein--nucleic-acid pairs need further testing for binding affinity and recognition specificity. New recognition pairs could support synthetic gene circuits in which different genes are controlled separately. Engineered zinc-finger transcription factors illustrate this principle: each regulator activates transcription through its matching DNA sites, with little activation through the sites recognized by other regulators~\citep{li2022syntheticcircuits}. Experimental coevolution has also produced selective RNA--protein interactions through changes in both partners~\citep{fukunaga2022orthogonal,fukunaga2025coevolved}. ComplexMPNN provides a way to generate candidate protein--RNA and protein--DNA recognition pairs for subsequent tests of structural compatibility and binding specificity.

\section{Methods}
\label{sec:method}

\subsection{Dataset construction}
\label{app:finebio}

\label{sec:dataset}

We curated \textbf{FineBio-Inv} from experimentally determined X-ray and cryo-EM structures in the RCSB Protein Data Bank (PDB)~\citep{berman2000protein}, using entries deposited up to August 25, 2025 (approximately 240{,}000 entries). Structures were filtered for quality and split by deposition date and sequence homology. We then constructed task-specific datasets, keeping each structure and any chains extracted from it in its assigned training, validation or test set.

\paragraph{Quality control.}
We excluded entries without a reported resolution or with resolution worse than 3.5~\AA. We discarded chains longer than 1000 residues or nucleotides. We also excluded entries if unknown or missing residues made up more than 20\% of any chain. For complexes with more than 20 chains, we randomly selected an interface residue and retained the 20 chains closest to it. Training structures were additionally restricted to a total length of at most 5000 residues across all chains.

\paragraph{Cofactor retention.}
In FineBio-Inv, ligand atoms and metal ions are retained only in entries containing RNA or DNA, where they provide chemical context for sequence design. Entries without nucleic acids provide only protein coordinates. During dataset curation, we remove water, glycan partners and components on the ligand-exclusion list used by structure-prediction pipelines~\citep{Alphafold3,wohlwend2024boltz1}, while retaining the protein and nucleic-acid structures. Further atom filtering at model input is described in Section~\ref{sec:fixed-atoms}.

\paragraph{Temporal split.}
We used January 1, 2022 as the temporal cutoff. PDB entries deposited before this date formed the candidate pool for training and validation; entries deposited on or after it formed the candidate pool for testing.

\paragraph{Homology filtering and split generation.}
Within each temporal pool, we removed close homologs using \texttt{MMseqs2}. Protein sequences were clustered at 40\% pairwise identity and nucleic-acid sequences at 80\% identity. We then enforced that no cluster spanned the pre-2022 and post-2022 pools. After homology filtering, the pre-2022 pool was divided into training and validation subsets in a 9:1 ratio using the same cluster assignments to avoid cross-split redundancy. After removing all structures homologous to the training set, we reserved the remaining post-2022 structures exclusively for testing.

\paragraph{Structural categories and task-specific datasets.}
The dataset includes protein monomers, multi-chain protein complexes, RNA-only and DNA-only structures, protein--nucleic-acid complexes, and two RNA--DNA complexes without protein. RNA-only and DNA-only structures can contain one or more chains. The dataset totals below count PDB structures. For nucleic-acid monomer tasks, we also extracted individual chains from complexes; these chains retained the split assignment of their parent structure. The resulting chain counts and task-specific selections are described in Section~\ref{app:protocols}.

After all filtering and partitioning steps, FineBio-Inv contains 129,524 training structures, 11,272 validation structures, and 4,698 temporally separated test structures. Both RNA--DNA complexes without protein are in the training set. The test set comprises 1,340 protein monomers, 113 RNA-only structures, 30 DNA-only structures, 3,056 protein--protein complexes, and 159 protein--nucleic-acid complexes. The separate monomer test sets contain 1,340 protein, 54 RNA and 23 DNA targets (Section~\ref{app:protocols}).

Length distributions are shown for protein, RNA and DNA monomers (Extended Data Fig.~\ref{si:fig:length_distributions}a,c,d) and for the total protein or nucleic-acid length within complexes (Extended Data Fig.~\ref{si:fig:length_distributions}b,e,f). These distributions combine the training, validation and test sets. Nucleic-acid chains are generally shorter than protein chains. No DNA monomer in the test set exceeds 100 nucleotides.

\subsection{ComplexMPNN architecture}
\label{sec:architecture}

\subsubsection{Design task and inputs}
\label{sec:task-mask-main}
\label{app:task-mask}

ComplexMPNN predicts amino acids and nucleotides at selected positions in a given complex structure. The design positions can span part of a chain, a complete chain or several components (Fig.~\ref{fig:teaser}b). The model uses the structure of the complex together with the known sequence at fixed positions to guide these predictions.

Let $\mathcal{I}=\{1,\ldots,N\}$ index the retained polymer residues. The design mask selects the positions $\mathcal{D}\subseteq\mathcal{I}$ to be designed. The sequences at the remaining positions $\overline{\mathcal{D}}=\mathcal{I}\setminus\mathcal{D}$ are provided as context and remain fixed. We model the conditional distribution of the sequences $s_{\mathcal{D}}$ at the design positions as
\begin{equation}
p_{\theta}\!\left(s_{\mathcal{D}}\mid
\mathbf{X},\boldsymbol{\tau},s_{\overline{\mathcal{D}}},
\mathcal{A},\mathcal{D}\right),
\label{eq:conditional-design}
\end{equation}
where $\mathbf{X}$ contains the atomic coordinates used to represent protein, RNA and DNA residues, $\boldsymbol{\tau}$ specifies protein, RNA or DNA at each position, and $\mathcal{A}$ contains the coordinates and element identities of retained ligand atoms and metal ions. The parameters are denoted by $\theta$. Coordinates are provided for both fixed and designable positions. The encoder represents the structure and chemical context of the complex. The decoder uses this representation together with the sequences at fixed positions to generate sequences at designable positions (Fig.~\ref{fig:teaser}a).

\label{app:tokenizer}
The model predicts one of 20 amino acids at protein positions, A/C/G/U at RNA positions, and A/C/G/T at DNA positions. These allowed identities form the alphabet $\mathcal{V}_{\tau_i}$ for position $i$. Input sequences can also contain an unknown-identity token where the sequence identity is unavailable and the mask token $\mathtt{M}$ at positions whose identity is hidden for prediction.

Below, $i$ and $j$ index residues, bold symbols denote vectors or arrays, and $f$ denotes a learned mapping. Multiple arguments to a learned mapping are concatenated. Node, edge and sequence representations have dimension 128, and $W$ denotes a learned linear projection. Encoder and decoder mappings have separate parameters, with sharing across positions as specified below. Norms are Euclidean.

\subsubsection{Geometric representation of the complex}
\label{sec:complex-repr-main}
\label{app:featurizer-details}

Protein and nucleic-acid residues differ in their atomic structure. We use atoms appropriate to each polymer type to describe individual residues, then represent contacts between residues through distances and relative orientations. Combining these contacts in one graph allows each design position to use structural information from its own chain and other chains in the complex.

Each amino acid or nucleotide forms one graph node. For protein residues, we use the coordinates of N, C$\alpha$, C and O. For nucleotides, we use P, C4$'$, N, O5$'$, O3$'$, C5$'$ and C3$'$, where N denotes the base atom bonded to the sugar: N1 for pyrimidines and N9 for purines.

The node center is C$\alpha$ for a protein and C4$'$ for a nucleotide. We connect each residue to its 32 nearest other residues in the complex, using center-to-center distances. Edge $(i,j)$ carries a message from residue $j$ to residue $i$, and $\mathcal{N}(i)$ denotes the incoming neighbors of $i$. Neighbors can belong to any chain or polymer type, so the same graph carries both intrachain and interchain messages. Smaller complexes use all available neighbors.

\paragraph{Invariant edge features.}
\label{app:universal-feats}
We describe residue contacts using interatomic distances and the directions of neighboring atoms. These directions are measured in each residue's local coordinate frame, so the features are invariant to rotation and translation of the complex. A protein frame uses (N, C$\alpha$, C), and a nucleotide frame uses (P, C4$'$, N). Let $(\mathbf{x}_0,\mathbf{x}_1,\mathbf{x}_2)$ be their coordinates in the listed order. The frame's origin is $\mathbf{x}_1$ and its axes are
\begin{equation}
\begin{aligned}
\mathbf{r}_1 &= \frac{\mathbf{x}_2-\mathbf{x}_1}{\|\mathbf{x}_2-\mathbf{x}_1\|},\\
\mathbf{u} &= \mathbf{x}_0-\mathbf{x}_1,
\qquad \mathbf{v}=\mathbf{u}-(\mathbf{u}\cdot\mathbf{r}_1)\mathbf{r}_1,\\
\mathbf{r}_2 &= \frac{\mathbf{v}}{\|\mathbf{v}\|},
\qquad \mathbf{r}_3=\mathbf{r}_1\times\mathbf{r}_2.
\end{aligned}
\end{equation}
A frame is valid only when all three atoms are present and both denominators in the axis definitions exceed $10^{-6}$~\AA{}. Features requiring an invalid frame are masked.

For proteins, a virtual C$\beta$ constructed from N, C$\alpha$ and C augments the four backbone atoms, following ProteinMPNN~\citep{ProteinMPNN}. Nucleotide features use the seven atoms defined above. For each graph edge, we calculate all pairwise distances between the selected atoms of its two residues. Three additional virtual points are constructed from each residue's reference-atom coordinates using learned coefficients, following PiFold~\citep{gao2022pifold}. Protein residues share one set of coefficients, and RNA and DNA residues share another. Pairwise distances between the virtual points on neighboring residues provide additional geometric features.

We map each distance $d$ to 16 features using radial basis functions (RBFs), $\operatorname{RBF}_k(d)=\exp[-((d-\mu_k)/\sigma)^2]$. The centers $\mu_k$ are evenly spaced from 2 to 22~\AA{}, with width $\sigma=1.25$~\AA{}. Each feature is largest when the distance is close to its center. Edge features also include directions of neighboring atoms measured in each residue's local frame and validity indicators for the required atoms and frames.

Protein and nucleic-acid residues use different atom sets. For each directed edge, we choose one of four projections according to the types of the receiving and sending residues: protein--protein, protein--nucleotide, nucleotide--protein or nucleotide--nucleotide. RNA and DNA share the nucleotide geometry representation. All four projections produce 128-dimensional edge representations for the shared encoder. Each edge also indicates whether the two residues belong to the same chain. For residues on the same chain, we encode their residue-index difference after clipping it to $\pm32$. We add these embeddings to the geometric edge representation.

\paragraph{Missing atoms and chain breaks.}
Missing atoms are excluded when computing distances and directions, while the remaining atoms of an incomplete residue can still contribute geometric information. If the atom defining the node center is missing, we use the centroid of the available atoms. Residues with no available coordinates are excluded from the graph.

When constructing the graph and cropping the structure, we retain information about which chain each residue belongs to and where the backbone is interrupted. We identify a chain break when adjacent reference atoms are separated by more than 4.5~\AA{} for protein C$\alpha$ atoms or 7.5~\AA{} for nucleic-acid C4$'$ atoms, or when either reference atom is missing. Residue indices increase by 100 across a break. These breaks also define boundaries for the chain fragments used by the hierarchical encoder (Section~\ref{app:encoder}).

\subsubsection{Ligand and metal-ion context}
\label{sec:fixed-atoms}

We include the element identities and distances of nearby ligand atoms and metal ions in each residue's initial representation. During message passing, the encoder combines this chemical information with the structural information from neighboring residues and chain fragments.

After dataset curation (Section~\ref{sec:dataset}), we further filter the atoms used as ligand and metal-ion context when preparing model inputs. A chemical-component exclusion list removes common buffers, cryoprotectants, precipitants, free halides and heavy-atom phasing derivatives. Examples include \texttt{SO4}, \texttt{PO4}, \texttt{GOL}, \texttt{EDO}, polyethylene glycols, \texttt{ACT}, \texttt{MES}, \texttt{TRS} and \texttt{MPD}. Retained functional metal ions include Zn, Mg, Mn, Fe, Ca, K, Na, Cu, Ni and Co. Free nucleotide cofactors such as ATP, GTP and ADP, and cofactors such as NAD, FAD, SAM and SAH, are explicitly retained. Atoms belonging to canonical or modified polymer residues are excluded from this context atom set; polymer geometry is represented separately using the atoms specified in Section~\ref{sec:complex-repr-main}. We remove hydrogen atoms and atoms without finite coordinates.

Each retained atom is described by its coordinate and atomic number, with a separate category for an unknown element; a metal ion contributes a single atom.

For residue $i$, $\mathcal{A}(i)\subseteq\mathcal{A}$ contains at most the 16 nearest retained atoms within a cutoff $d_{\mathrm{cut}}=16$~\AA{}, with $d_{ia}<d_{\mathrm{cut}}$. For each atom $a$ in this neighborhood, the feature vector $\mathbf{a}_{ia}$ combines radial basis functions of the atom's distance $d_{ia}$ from the residue center with embeddings of the atom's element, the residue's polymer type and the atom's role as fixed context. The encoded contribution of atom $a$ to residue $i$ is
\begin{equation}
\mathbf{w}_{ia}=\tfrac12\bigl[1+\cos(\pi d_{ia}/d_{\mathrm{cut}})\bigr]\,
\operatorname{softplus}\!\bigl(f_{\mathrm{atom}}(\mathbf{a}_{ia})\bigr).
\end{equation}
The radial basis has 16 centers spanning 0--16~\AA{} and width 1~\AA{}. The cosine factor reduces the contribution smoothly to zero at the cutoff. For each residue, we combine the average encoded features of its neighboring atoms with the atom count, so the representation includes both the local chemical features and the number of nearby atoms:
\begin{equation}
\mathbf{c}_i=f_{\mathrm{context}}\!\left(
\frac{1}{|\mathcal{A}(i)|}\sum_{a\in\mathcal{A}(i)}\mathbf{w}_{ia},
\log(1+|\mathcal{A}(i)|)\right).
\end{equation}
This expression applies to nonempty neighborhoods; otherwise $\mathbf{c}_i=\mathbf{0}$. The vector $\mathbf{c}_i$ initializes the residue state before the first encoder block. Ligand and metal-ion coordinates remain fixed throughout sequence generation.

\subsubsection{Hierarchical graph neural network encoder}
\label{app:encoder}

The encoder combines local residue contacts with interactions between chain fragments. Residue messages describe the immediate chemical and geometric environment. Fragment messages provide information from consecutive residues surrounding those contacts, including fragments on partner chains. Each block first updates residue and edge representations, then exchanges information between fragments and returns it to the residues.

Residue states start from $\mathbf{h}_i=\mathbf{c}_i$, and edge states $\mathbf{e}_{ij}$ contain the projected geometric features. During message passing, the edge features supply geometric information to the residue states. The same residue graph and fragment assignments are used in all six encoder blocks. Polymer sequence identities enter through the decoder.

The equations below describe successive updates within one block; each update is applied to all residues, edges or fragments in parallel. The arrow $\leftarrow$ denotes an update using the current states on its right-hand side. $\operatorname{LN}$ denotes layer normalization and $\operatorname{Dropout}$ uses probability 0.1 during training and is disabled during generation. The mappings and normalization parameters are shared across positions and learned separately in each block; block indices are omitted for readability.

\paragraph{Residue interactions.}
We use attention to weight the information from neighboring residues. For each contact, the encoder uses both residue representations and their connecting edge to calculate a message and its weight. These messages are combined across neighbors using four attention heads, following PiFold~\citep{gao2022pifold}:
\begin{equation}
\begin{aligned}
\mathbf{v}_{ij}&=f_v(\mathbf{h}_i,\mathbf{e}_{ij},\mathbf{h}_j),\\
\alpha_{ij}^{r}&=\operatorname{softmax}_{j\in\mathcal{N}(i)}
\left(\frac{[f_a(\mathbf{h}_i,\mathbf{e}_{ij},\mathbf{h}_j)]_r}{\sqrt{32}}\right),\\
\mathbf{m}_i&=W_o\operatorname{concat}_{r=1}^{4}
\left(\sum_{j\in\mathcal{N}(i)}\alpha_{ij}^{r}\mathbf{v}_{ij}^{r}\right).
\end{aligned}
\end{equation}
Here $\mathbf{v}_{ij}^{r}$ is the $r$th 32-dimensional slice of the 128-dimensional value vector, and $[f_a(\cdot)]_r$ is the $r$th component of the four-dimensional attention output. Softmax is taken over the incoming neighbors of residue $i$ separately for each head. A residue can therefore assign different weights to contacts within its chain and contacts with its partners. An empty neighborhood gives $\mathbf{m}_i=\mathbf{0}$.

We update each residue representation using the combined messages and a position-wise feed-forward network:
\begin{equation}
\begin{aligned}
\mathbf{h}_i&\leftarrow\operatorname{LN}_1\!\left(
\mathbf{h}_i+\operatorname{Dropout}(\mathbf{m}_i)\right),\\
\mathbf{h}_i&\leftarrow\operatorname{LN}_2\!\left(
\mathbf{h}_i+\operatorname{Dropout}(F_{\mathrm{enc}}(\mathbf{h}_i))\right).
\end{aligned}
\end{equation}
Here $F_{\mathrm{enc}}$ applies the same feed-forward network independently to each residue. We then update each edge using the updated representations of the two residues it connects. A further layer normalization is applied to the residue representations:
\begin{equation}
\begin{aligned}
\mathbf{e}_{ij}&\leftarrow\operatorname{LN}_3\!\left(\mathbf{e}_{ij}+
\operatorname{Dropout}\!\left(f_e(\mathbf{h}_i,\mathbf{e}_{ij},
\mathbf{h}_j)+\mathbf{b}_{\rho(i,j)}\right)\right),\\
\mathbf{h}_i&\leftarrow\operatorname{LN}_4(\mathbf{h}_i).
\end{aligned}
\end{equation}
The embedding $\mathbf{b}_{\rho(i,j)}$ identifies the molecular types of the receiving residue $i$ and sending residue $j$, in that order: protein/protein, protein/nucleotide, nucleotide/protein or nucleotide/nucleotide. This embedding carries the residue types into the edge update.

\paragraph{Interactions between chain fragments.}
We combine consecutive residues into fragments to exchange information between regions of the interacting chains. Each fragment contains up to eight consecutive residues and does not cross a chain boundary or a backbone break. The residue representations are combined in chain order to form a fragment representation. For shorter fragments, unused positions are filled with zeros, and a binary vector $\mathbf{b}_k\in\{0,1\}^{8}$ identifies the occupied positions in fragment $k$.

We connect two fragments if a residue in one is connected to a residue in the other by a graph edge. These fragment edges retain the direction of the residue edges. We also connect consecutive fragments in the same uninterrupted chain segment in both directions. Duplicate edges and self-edges are removed. For fragment $k$, $\mathcal{N}_F(k)$ denotes its incoming fragment neighbors. We update its representation by adding the average message from these neighbors:
\begin{equation}
\begin{aligned}
\mathbf{p}_k&=f_F(\mathbf{h}_{k,1},\ldots,\mathbf{h}_{k,8},\mathbf{b}_k),\\
\mathbf{p}_k&\leftarrow\mathbf{p}_k+
\frac{1}{\max(1,|\mathcal{N}_F(k)|)}
\sum_{k'\in\mathcal{N}_F(k)}f_{\mathrm{msg}}(\mathbf{p}_k,\mathbf{p}_{k'}).
\end{aligned}
\end{equation}
Here $f_F$ constructs the fragment representation from the ordered residue states $\mathbf{h}_{k,1},\ldots,\mathbf{h}_{k,8}$ and occupancy indicator $\mathbf{b}_k$. A fragment with no neighbors receives a zero message, with the denominator set to one. Let $\phi(i)$ be the index of the fragment containing residue $i$ and $\mathbf{o}_i$ its eight-dimensional one-hot encoding of position within that fragment. After the fragments exchange messages, we update each residue using its own representation, its fragment's representation and its position within that fragment. The residue edges are then updated:
\begin{equation}
\begin{aligned}
\mathbf{h}_i&\leftarrow\operatorname{LN}_F\!\left(\mathbf{h}_i+
\operatorname{Dropout}\!\left(f_R(\mathbf{h}_i,
\mathbf{p}_{\phi(i)},\mathbf{o}_i)\right)\right),\\
\mathbf{e}_{ij}&\leftarrow\operatorname{LN}_{FE}\!\left(\mathbf{e}_{ij}+
\operatorname{Dropout}\!\left(f_{FE}(\mathbf{h}_i,\mathbf{e}_{ij},\mathbf{h}_j)\right)\right).
\end{aligned}
\end{equation}
The updated residue and edge representations enter the next encoder block. After six blocks, we denote the final states by $(\mathbf{H},\mathbf{E})$; these provide the structural input to the decoder.

\subsubsection{Coupled discrete flow decoder}
\label{sec:decoder-main}

The structural encoding $(\mathbf{H},\mathbf{E})$ is computed once and reused throughout generation. We use masked discrete flow matching~\citep{gat2024discrete} to update designable positions in parallel and revise earlier choices as neighboring sequences change. At each generation step, the same three-layer GNN combines this encoding with the sequences at fixed positions and the current sequences at designable positions. Predicted probabilities are used to sample amino acids or nucleotides at positions selected for unmasking. Remasking allows previously assigned positions to be sampled again in later steps~\citep{nisonoff2025unlocking}. These updates let each designable position use the current sequences at neighboring positions throughout generation.

\paragraph{Sequence-conditioned prediction.}
Flow time $t$ tracks progress through generation, from 0 to 1. Generation begins with all designable positions masked at $t=0$ and ends with a complete sequence at $t=1$. At flow time $t$, the current sequence $s_t$ combines sequence identities at fixed positions with residue identities or mask tokens at designable positions. Both residues connected by an edge contribute their sequence information to the GNN. Updating the edge and residue representations together allows each prediction to depend on the sequences on both sides of a contact.

The base sequence representation $\mathbf{z}_i$ is the sum of embeddings of the current token and its status as fixed, masked or unmasked. At masked design positions, probabilities $\boldsymbol{\pi}_i$ from an earlier prediction provide feedback about possible amino acids or nucleotides. A learned mapping of these probabilities and an availability indicator produces the feedback vector $\mathbf{g}_i$. This vector is zero at fixed or unmasked positions and whenever no earlier prediction is available. We denote the sequence representation including feedback by $\widetilde{\mathbf{z}}_i$. The initial decoder states are
\begin{equation}
\begin{aligned}
\widetilde{\mathbf{z}}_i&=\mathbf{z}_i+\mathbf{g}_i,\\
\mathbf{h}_i^0 &= \mathbf{H}_i+
f_{\mathrm{time}}\bigl(t,1-t,\sin(\pi t),\cos(\pi t)\bigr)
+W_s\widetilde{\mathbf{z}}_i+\mathbf{g}_i,\\
\mathbf{e}_{ij}^0&=\mathbf{E}_{ij}\quad(j\in\mathcal{N}(i)),
\qquad \mathbf{e}_{ii}^0=\mathbf{e}_{\mathrm{self}}.
\end{aligned}
\end{equation}
Here $f_{\mathrm{time}}$ embeds flow time using parameters shared across generation steps, and $W_s$ projects the sequence representation. Feedback enters the initial residue state through both $W_s\widetilde{\mathbf{z}}_i$ and the added $\mathbf{g}_i$. The same $\widetilde{\mathbf{z}}_i$ is used in every GNN layer. Self-edges with learned initial state $\mathbf{e}_{\mathrm{self}}$ allow residues to use their own sequence information. Fixed and designable positions both participate in message passing.

For decoder layers $\ell=0,1,2$, each contact representation, including self-edges, is first updated using the states and sequence information of both residues. The superscript $\ell$ indexes GNN layers; dependence on the current flow time is implicit:
\begin{equation}
\mathbf{e}_{ij}^{\ell+1}=\mathbf{e}_{ij}^{\ell}+
f_e^{\ell}(\mathbf{e}_{ij}^{\ell},\mathbf{h}_i^{\ell},\mathbf{h}_j^{\ell},\widetilde{\mathbf{z}}_i,\widetilde{\mathbf{z}}_j).
\end{equation}
Messages combine these updated contact representations with the neighboring sequences and current residue states:
\begin{equation}
\mathbf{m}_i^{\ell}=
\sum_{j\in\mathcal{N}(i)\cup\{i\}}
f_m^{\ell}(\mathbf{h}_i^{\ell},\mathbf{e}_{ij}^{\ell+1},\widetilde{\mathbf{z}}_j,\mathbf{h}_j^{\ell}).
\end{equation}
Here $f_m^{\ell}$ includes the fixed message scaling. Residual message and feed-forward updates then produce the next residue states:
\begin{equation}
\begin{aligned}
\widehat{\mathbf{h}}_i^{\ell+1}
 &=\operatorname{LN}^{\ell}_{D1}\!\left(\mathbf{h}_i^{\ell}
       +\operatorname{Dropout}(\mathbf{m}_i^{\ell})\right),\\
\mathbf{h}_i^{\ell+1}
 &=\operatorname{LN}^{\ell}_{D2}\!\left(\widehat{\mathbf{h}}_i^{\ell+1}
       +\operatorname{Dropout}(F^{\ell}_{\mathrm{dec}}(\widehat{\mathbf{h}}_i^{\ell+1}))\right),
\end{aligned}
\end{equation}
where $F^{\ell}_{\mathrm{dec}}$ is a position-wise feed-forward network. These updates operate on the same within-chain and cross-chain edges. Across successive layers, a residue's prediction can respond to sequence choices at contacting partners and to the context that those partners have gathered.

A linear output layer shared across positions maps the final decoder states to unnormalized scores (logits) $\mathbf{l}_i$. We convert these scores to probabilities over the amino acids or nucleotides allowed at each position. For a token $a$ in this alphabet,
\begin{equation}
\begin{aligned}
\mathbf{l}_i&=W_{\mathrm{out}}\mathbf{h}_i^{3}+\mathbf{b}_{\mathrm{out}},\\
p_{\theta,i}(a\mid s_t,t,\mathbf{H},\mathbf{E},\boldsymbol{\pi})
 &=\frac{\exp(l_{i,a})}{\sum_{a'\in\mathcal{V}_{\tau_i}}\exp(l_{i,a'})},
 \qquad a\in\mathcal{V}_{\tau_i}.
\end{aligned}
\end{equation}
Here $l_{i,a}$ is the logit for amino acid or nucleotide $a$ at position $i$, and $\boldsymbol{\pi}$ collects the feedback probabilities across positions. The design mask and polymer types are implicit in the conditioning, and probabilities outside the canonical alphabet are zero. At each new flow time, the decoder starts from the structural encoding together with the updated sequence, time and probability feedback.

\paragraph{Masked-sequence training.}
\label{app:training-details}
We train the decoder to recover native amino acids and nucleotides from the complex structure and partially masked sequences. Flow time $t$ controls how much of the native sequence is visible during training: larger values leave more positions unmasked.

Let $s_i^*$ denote the native token, and let $\mathcal{S}\subseteq\mathcal{D}$ contain designable positions with a known identity and valid reference atom (C$\alpha$ for proteins or C4$'$ for nucleic acids). For each complex, we set $t=0$ with probability 0.1 and otherwise sample $t$ uniformly from $[0,1)$. At each position in $\mathcal{S}$, we independently retain the native token with probability $t$ or replace it with a mask with probability $1-t$:
\begin{equation}
q_t(s_{t,i}\mid s_i^*)=t\,\delta_{s_i^*}(s_{t,i})+
(1-t)\,\delta_{\mathtt{M}}(s_{t,i}).
\end{equation}
Here $\delta_a$ assigns probability one to token $a$. Fixed positions keep their sequence identities. Designable positions outside $\mathcal{S}$ remain masked and are excluded from the loss.

\begin{samepage}
The loss is averaged over the masked positions with known native identities, $\mathcal{M}_t=\{i\in\mathcal{S}:s_{t,i}=\mathtt{M}\}$. For complex $b$ at its sampled time $t_b$, we abbreviate this set as $\mathcal{M}_b$. Writing the decoder's predicted probabilities as $p_{\theta,i}(a)$, we use cross-entropy with label smoothing \mbox{$\epsilon_{\mathrm{LS}}=0.05$}:
\begin{equation}
\begin{aligned}
\mathcal{L}_i={}&-(1-\epsilon_{\mathrm{LS}})\log p_{\theta,i}(s_i^*)
-\frac{\epsilon_{\mathrm{LS}}}{|\mathcal{V}_{\tau_i}|}
\sum_{a\in\mathcal{V}_{\tau_i}}\log p_{\theta,i}(a),\\
\mathcal{L}={}&\frac{\sum_b\sum_{i\in\mathcal{M}_b}\mathcal{L}_i^{(b)}}
{\sum_b|\mathcal{M}_b|}.
\end{aligned}
\label{eq:loss}
\end{equation}
\end{samepage}
Here $b$ indexes all complexes contributing to one optimizer update, across GPUs and across the batches whose gradients are accumulated before that update (microbatches). Every masked position in the loss receives equal weight, with no additional weighting by flow time. Label smoothing assigns most of the target probability to the native identity and distributes the remaining mass equally over all allowed amino acids or nucleotides, including the native identity. We skip updates with no masked positions available for supervision.

We apply self-conditioning in half of the training microbatches to train the decoder to use probability feedback. The decoder runs twice on the same masked sequence, flow time and structural encoding. The first pass supplies amino-acid or nucleotide probabilities as feedback at masked design positions. The loss is calculated from the second pass, and gradients do not pass through the first prediction. The other half of the microbatches use a single pass without feedback. Unmasked positions provide their token embeddings in both cases.

\paragraph{Sequence generation.}
\label{app:inference-details}
Generation starts at $t=0$ with all designable positions masked. We advance flow time in equally spaced steps. At each step, the decoder uses the current sequence and the encoded complex to predict amino-acid or nucleotide probabilities. Selected masked positions are filled by sampling from these probabilities (unmasking). Previously filled positions can be masked again so that their identities can be revised in later steps (remasking).

For a step from $t$ to $t+\Delta t$, where $0\leq t<t+\Delta t\leq1$, we sample identities from $\operatorname{softmax}(\mathbf{l}_i/T)$ over the allowed amino acids or nucleotides. The sampling temperature $T>0$ controls how strongly sampling favors high-probability amino acids or nucleotides; lower temperatures concentrate the distribution on these identities. At every step except the last, the probabilities of unmasking and remasking are
\begin{equation}
u_t=\min\!\left(1,\Delta t\frac{1+\eta t}{1-t}\right),
\qquad r_t=\min(1,\Delta t\eta),
\end{equation}
with remasking rate $\eta=1$. Each masked position is filled with probability $u_t$, and each filled design position is masked again with probability $r_t$. Other positions remain unchanged. At the final step, we set $u_t=1$ and $r_t=0$ to fill all remaining masks and keep the identities already assigned.

All updates within a step use the sequence at the start of that step and are applied in parallel. These discrete steps approximate the continuous-time flow. The first step uses no probability feedback. From the second step onward, the decoder also receives the previous step's predicted probabilities, before temperature scaling, as feedback. The set of designable positions, sequences at fixed positions and all input coordinates remain unchanged throughout generation. Benchmark settings are given in Section~\ref{sec:training-settings}.

\subsection{Training and inference settings}
\label{sec:training-settings}

The model has six encoder blocks and three decoder layers, with 128-dimensional node and edge representations. Each block and layer has its own parameters. The decoder parameters are shared across all generation steps.

\paragraph{Training examples and cropping.}
For each training example, we choose which chains to redesign. We either redesign all chains together or keep some at their native sequences as context. Whenever a chain is selected for redesign, all other chains with the same sequence are also selected. This prevents an identical fixed chain from revealing the target sequence. We sample from the full curated training set, increasing the sampling frequency of protein--nucleic-acid complexes. We do not subsample examples by sequence cluster during training.

We randomly crop large complexes each time they are sampled for training, retaining at most 3,000 residues from both the chains being designed and their fixed partners. Within this limit, we include additional chains that lie within 12~\AA{} of the already retained part of the structure. We group examples into batches containing at most 6,000 residues and 32 examples per GPU.

\paragraph{Optimization.}
For the monomer benchmarks, we train ComplexMPNN with the ProteinInvBench codebase and no coordinate noise. This applies to both the unified model trained on the complete FineBio-Inv dataset and the models trained on a single molecular type. For the complex benchmarks, we add Gaussian noise with standard deviation 0.02~\AA{} to valid polymer coordinates during training. Both settings use the same architecture.

We train for 100 epochs using Adam with $\beta_1=0.9$, $\beta_2=0.98$ and $\epsilon_{\mathrm{Adam}}=10^{-9}$, and clip the gradient norm at 1. The learning rate rises linearly to $2\times10^{-3}$ during warmup, then follows a cosine decay schedule with a minimum of $10^{-5}$. Training runs on four NVIDIA RTX 4090 GPUs with bfloat16 mixed precision. We accumulate gradients over six microbatches before each optimizer update.

\paragraph{Inference settings.}
For the main benchmarks, ComplexMPNN generates three samples per target using 50 equally spaced flow steps at temperature 0.1. Each sample contains one sequence for each designed chain. Exceptions are described in the corresponding benchmark protocols. The sampling-step ablation is described in Section~\ref{sec:component-ablations}.

\subsection{Computational evaluation}
\label{app:protocols}

\subsubsection{Common evaluation protocol}
\label{app:metrics}

The benchmarks assess recovery of native sequences and refolding of designed sequences. Each comparison uses the same targets and design positions for all methods. Unless otherwise specified, each method generates three sequence samples per target, and we average scores across samples before averaging across targets or chains. The sections below describe the inputs, datasets and baseline models for each task. Structural evaluation follows a common AlphaFold3 protocol, with task-specific analyses described alongside each benchmark. ComplexMPNN sampling settings are given in Section~\ref{sec:training-settings}.

We predict structures from designed and native sequences with AlphaFold3~\citep{Alphafold3}, without multiple-sequence alignments (MSAs) or structural templates. For each monomer or complex input, AlphaFold3 generates five candidate structures using the same model seed across comparisons. We select the candidate with the highest AlphaFold3 ranking score and compare it with the target structure using RMSD and TM-score.

For complex design, AlphaFold3 predicts the full complex using the designed sequences together with the native sequences at fixed positions. The protein, RNA and DNA molecular types are retained. Protein-chain TM-score and RMSD are calculated by aligning each predicted protein chain independently to its target. Each comparison uses the same protein chains for all methods.

\subsubsection{Evaluation metrics and statistical summaries}

Sequence metrics describe recovery of native identities, and structural metrics compare predicted structures with their targets. Region-specific analyses use a 5~\AA{} cutoff for interface recovery and a wider 10~\AA{} cutoff for interface composition to include electrostatic effects beyond direct contacts.

\paragraph{Sequence metrics.}

Sequence recovery is the fraction of scored design positions at which the generated and native sequences agree. We score positions in $\mathcal{S}\subseteq\mathcal{D}$ with usable native labels and coordinates, as defined above. For one design, with $s_i^{\text{pred}}$ the generated token, $s_i^*$ the native token and $\mathbb{I}(\cdot)$ the indicator function,
\begin{equation}
\text{Recovery} = \frac{1}{|\mathcal{S}|} \sum_{i \in \mathcal{S}} \mathbb{I}\big(s_i^{\text{pred}} = s_i^*\big).
\end{equation}
Only designs with at least one scored position enter the mean. We average recovery across targets, giving each target equal weight. Each RNA or DNA chain in Extended Data Table~\ref{tab:na_design_final_split} counts as one target. The context controls pool residues within groups defined by distance from the partner, as specified in Section~\ref{sec:context-controls}.

Macro-F1 averages the class-wise harmonic means of precision and recall, giving each evaluated amino-acid or nucleotide class equal weight. Let $\mathcal{K}$ denote the classes included by the evaluation protocol, and $P_k$ and $R_k$ the precision and recall of class $k$,
\begin{equation}
\text{Macro-F1} = \frac{1}{|\mathcal{K}|} \sum_{k \in \mathcal{K}} \frac{2 \cdot P_k \cdot R_k}{P_k + R_k}.
\end{equation}
Undefined class precision or recall is set to zero, and a class contributes zero when $P_k+R_k=0$. Unless otherwise specified, we calculate macro-F1 for each design over classes observed in either the native or generated sequence and average the scores across targets with equal weight. The RNA--DNA transfer analysis averages over classes present in the native labels.

\paragraph{Structural metrics.}

RMSD is the root-mean-square distance between corresponding representative atoms after superposition. The US-align~\citep{zhang2022usalign} comparisons use C$\alpha$ for proteins and C3$'$ for nucleic acids. Let $L_{\text{aligned}}$ be the number of aligned residue pairs, and let $\mathbf{x}_i^{\text{pred}}$ and $\mathbf{x}_i^{\text{target}}$ be the corresponding coordinates in the prediction and target after superposition,
\begin{equation}
\text{RMSD} = \sqrt{\frac{1}{L_{\text{aligned}}} \sum_{i=1}^{L_{\text{aligned}}} \big\| \mathbf{x}_i^{\text{pred}} - \mathbf{x}_i^{\text{target}} \big\|^2}.
\end{equation}

TM-score~\citep{zhang2004scoring} measures structural similarity, with each aligned pair's contribution decreasing as the distance between its representative atoms increases. For an alignment of one polymer type, let $L_{\text{ref}}$ be the full target length and $d_i$ the distance for aligned pair $i$. The scaling factor $d_0$ depends on the target length and molecule type:
\begin{equation}
\text{TM-score} = \frac{1}{L_{\text{ref}}} \sum_{i=1}^{L_{\text{aligned}}} \frac{1}{1 + (d_i / d_0)^2}.
\end{equation}
RMSD is averaged over the aligned residue pairs, whereas TM-score is normalized by the full target length. Lower RMSD and higher TM-score indicate closer agreement with the target structure.

We compare each AlphaFold3 prediction with its target structure and define successful refolding as TM-score $>0.5$ for proteins, TM-score $>0.4$ for RNA, and both TM-score $>0.3$ and RMSD $<3$~\AA{} for DNA. The success rate is the fraction of evaluated designs that meet the corresponding criteria. With $n_{\text{seq}}$ designs evaluated,
\begin{equation}
    \text{Success rate} = \frac{1}{n_{\text{seq}}} \sum_{j=1}^{n_{\text{seq}}} \mathbb{I}\big(\text{design } j \text{ is successful}\big).
\end{equation}

\subsubsection{Protein monomer benchmark}

For protein monomers, we design the complete amino-acid sequence from a single-chain backbone. The dataset contains FineBio-Inv structures with one protein chain and no additional biopolymer partners. It includes 50{,}107 training structures, 5{,}390 validation structures and 1{,}340 test structures. For both sequence and structural metrics, we report length groups of \textit{short} ($L<100$, $n=77$), \textit{medium} ($100\leq L<300$, $n=553$) and \textit{long} ($300\leq L\leq1000$, $n=710$), where $L$ is the protein length in residues. Each test protein contributes equally to the overall mean.

The baselines are StructGNN~\citep{GraphTrans}, GraphTrans~\citep{GraphTrans}, GVP~\citep{gvp}, PiFold~\citep{gao2022pifold} and ProteinMPNN~\citep{ProteinMPNN}, retrained using their official implementations on the protein monomer training set. At evaluation, all methods use the same backbone inputs and design positions.

To examine how the training data affect protein design, we train the same architecture on the protein monomer training set (\textbf{ComplexMPNN-Monomer}) and on the complete FineBio-Inv training set (\textbf{ComplexMPNN}). The complete dataset includes protein complexes and nucleic acids in addition to protein monomers. Both models are evaluated on the same protein monomer test set.

\subsubsection{Nucleic-acid monomer benchmarks}
\label{app:na-chain-extraction}
For RNA and DNA monomers, we design each nucleic-acid sequence from its isolated chain structure. Because many nucleic-acid chains occur within larger complexes, we include chains extracted from FineBio-Inv protein--nucleic-acid and nucleic-acid--ligand complexes. Each chain retains the training, validation or test assignment of its parent structure.

The RNA dataset contains 1{,}873 training chains, 53 validation chains and 54 test chains. The DNA dataset contains 2{,}938 training chains, 21 validation chains and 23 test chains. Test chains are grouped as \textit{short} (0--50 nucleotides), \textit{medium} (50--100 nucleotides), or \textit{long} (100--1000 nucleotides). The DNA test set contains 15 short and 8 medium chains.

Following RDesign~\citep{RDesign}, we use StructGNN~\citep{GraphTrans}, GraphTrans~\citep{GraphTrans} and PiFold~\citep{gao2022pifold} as the general graph-based baselines for RNA and DNA monomer design.

The RNA comparison also includes RDesign~\citep{RDesign}, gRNAde~\citep{grnade} and RhoDesign~\citep{rhodesign}. All RNA baselines except RhoDesign are retrained on the FineBio-Inv RNA monomer training set and evaluated on the corresponding test chains. gRNAde receives a single conformation per structure. RhoDesign uses its released checkpoint in tertiary-structure mode, with secondary-structure constraints disabled.

For DNA monomers, StructGNN, GraphTrans and PiFold are retrained on the FineBio-Inv DNA training set and evaluated on its test set.

We also train ComplexMPNN on RNA data alone (ComplexMPNN-RNA) and on DNA data alone (ComplexMPNN-DNA). Each model uses the same training, validation and test sets as the corresponding baselines.

\subsubsection{Protein--protein complexes}

We redesign all protein chains together, using only the protein backbone coordinates of each complex as structural input (Fig.~\ref{fig:complex}a--c). We use FineBio-Inv structures containing at least two protein chains and no nucleic-acid chains, retaining the original training, validation and test splits. The candidate set for structural evaluation contains 1,084 test complexes with a total protein length of at most 1,000 residues.

We compare ComplexMPNN with ProteinMPNN retrained on the protein chains from all protein-containing structures in the FineBio-Inv training set, including protein monomers, protein--protein complexes and the protein components of protein--nucleic-acid complexes. Both methods use the same backbone coordinates and design positions. Recovery is calculated over all scored design positions within each complex.

We also repeat the comparison on chains for which AlphaFold3 predicts the experimental fold from the native sequence. We select chains whose native-sequence predictions have TM-score $\geq0.5$ against the experimental structure, following the approximate same-fold criterion for proteins~\citep{xu2010significant}. The same selected chains are used for both methods.

\subsubsection{Protein--nucleic-acid complexes}

\paragraph{Protein design with fixed nucleic acids.}
This task redesigns every protein chain while retaining the nucleic-acid coordinates and native sequences. ComplexMPNN uses the full polymer structure and fixed nucleotide identities; LigandMPNN uses the protein backbone and the surrounding nucleic-acid atoms.

Entries with PDB IDs present in either model's training or validation sets were excluded. The resulting candidate sets contain 137 complexes from the FineBio-Inv test set and 57 from LigandMPNN's released protein--nucleic-acid test set. For recovery, we include only targets evaluated by both models and compare the same design positions within each complex. For structural evaluation, we further restrict the FineBio-Inv set to complexes with at most 1,000 residues. In both datasets, we compare TM-score and RMSD only for protein chains with results from both methods. These selections mean that the final numbers of evaluated targets and chains differ from the candidate set sizes. The two datasets are analyzed separately in Fig.~\ref{fig:complex}.

The LigandMPNN baseline uses the released \texttt{ligandmpnn\_v\_32\_005\_25.pt} checkpoint.

\paragraph{Evaluation by interface confidence.}
For the LigandMPNN benchmark, we also evaluate complexes whose AlphaFold3 predictions from native sequences have ipTM $\geq0.6$~\citep{Alphafold3}. We include all designed protein chains from these complexes with results from both methods. We chose 0.6 as the analysis cutoff based on the lower boundary of the intermediate-confidence range in the AlphaFold-Multimer guidance: scores of 0.6--0.8 are intermediate, and scores above 0.8 indicate high confidence~\citep{EBIAlphaFoldConfidence}. We report the FineBio-Inv protein--nucleic-acid subset without an ipTM filter because too few native predictions pass it. Each panel specifies the test set and selection criterion.

\paragraph{Nucleic-acid design with fixed proteins.}
This task designs bound RNA or DNA sequences with the protein sequence fixed and the full complex structure retained. ComplexMPNN predicts the nucleotides using both structural information and the fixed protein sequence. The RNA baselines gRNAde and RhoDesign use the isolated RNA structure extracted from each complex. RhoDesign uses its released weights in tertiary-structure mode, while gRNAde uses the model retrained on the FineBio-Inv RNA monomer training set (Section~\ref{app:na-chain-extraction}). For DNA, we evaluate ComplexMPNN on the full protein--DNA test set. Comparisons with NA-MPNN for RNA and DNA design use complexes not included in either model's training or validation set (Section~\ref{app:na-mpnn}).

We classify RNA and DNA chains as short ($<50$ designed nucleotides), medium (50--99) or long (100--1{,}000). Extended Data Table~\ref{tab:na_design_final_split} reports sequence recovery and macro-F1 for each group and overall.

\subsubsection{Comparison with NA-MPNN}
\label{app:na-mpnn}

We compare against NA-MPNN~\citep{kubaney2025rna} on RNA monomers and nucleic-acid design in complexes. NA-MPNN represents proteins and nucleic acids in a shared graph. Both comparisons use its released design checkpoint (\texttt{s\_19137.pt}) and inference code, at sampling temperature 0.1 with one sample per structure. We identify overlap with NA-MPNN's training and validation sets by matching PDB IDs against its released split lists.

\paragraph{RNA monomers.}
Both models could evaluate 52 structures from our RNA test set. Of these, 26 were included in NA-MPNN's training data, which were based on a January 2025 snapshot of the PDB. Its released design training split lists 12,930 PDB entries; our training split contains 2,316 entries with at least one RNA or DNA chain.

We report results separately for structures included in NA-MPNN's training set and structures absent from both models' training and validation sets, comparing sequence recovery, TM-score and RMSD within each subset (Extended Data Table~\ref{tab:na_mpnn_leakage}).

\paragraph{Protein--nucleic-acid complexes.}
For complex design, we hold the protein at its native sequence and redesign every nucleic-acid chain simultaneously. The evaluation set contains 44 complexes absent from both models' training and validation sets. Because NA-MPNN does not model cofactors, we omit ligand atoms and metal ions from the ComplexMPNN input for this comparison. For both methods, the output alphabet is restricted to A/C/G/U at RNA positions and A/C/G/T at DNA positions.

Recovery is summarized over all nucleic-acid positions and separately over RNA and DNA positions in these joint designs (Extended Data Table~\ref{tab:na_mpnn_complex}b).

\subsection{Context controls and ablations}

The context controls used a fixed trained model to assess how changes to the nucleic-acid partner or metal element identities affected protein sequence predictions. We measured sequence recovery after sampling and amino-acid probabilities at masked protein positions. The RNA--DNA pretraining and encoder comparisons used separately trained models. The sampling-step comparison used a fixed model with different numbers of generation steps.

\subsubsection{Nucleic-acid context controls}
\label{sec:context-controls}

\paragraph{Recovery by distance from the partner.}
To assess how nucleic-acid context affects protein sequence recovery, we compared three conditions: the native partner, removal of the partner, and permutation of the partner sequence at unchanged coordinates (Fig.~\ref{fig:molecular_context}a). We evaluated sampled protein sequences for the same 57 complexes from the LigandMPNN test set, scoring the same protein positions against the native sequences in all conditions. Nucleotide identities were shuffled within each chain, preserving chain length and base composition. The structural representation was identical across permutations. We used three independent shuffles, with the sequence-sampling seed and temperature of 0.1 held fixed.

We grouped protein residues by their minimum atom-to-atom distance from the nucleic-acid partner in the original complex, using the same position groups in all conditions. For the permutation condition, we first averaged recovery over the three shuffles within each complex and distance group. We then combined complexes within each distance group, weighting each complex by its number of scored positions in that group. This gives equal weight to each scored residue. For each distance group, we report recovery with the native partner minus recovery after partner removal or sequence permutation. We retained 4BHM and 6FQR, whose partner sequences were unchanged by permutation.

\paragraph{Interface residue composition.}
To assess amino-acid preferences at the interface, we analyzed the model's predicted probabilities with all protein positions masked (Fig.~\ref{fig:molecular_context}d,e). For each of the 159 protein--nucleic-acid complexes in the FineBio-Inv test set, we compared predictions with the nucleic-acid partner present or removed, holding protein coordinates and model weights fixed. We defined interface positions as protein residues with a minimum atom-to-atom distance of at most 10~\AA{} from the partner in the original complex. All other positions formed the non-interface group. These position sets were the same in both conditions.

For each complex and region, we calculated the expected fraction of each amino acid by averaging its predicted probability across the selected positions. For residue groups, we summed the probabilities of the constituent amino acids at each position before averaging. Figure~\ref{fig:molecular_context}d shows composition with the partner present minus composition after partner removal, averaged with equal weight for each complex. Figure~\ref{fig:molecular_context}e shows the expected fraction of basic residues (Arg+Lys) minus the expected fraction of acidic residues (Asp+Glu) in each complex, separately for interface and non-interface positions. Native compositions were calculated from the observed amino acids in each region. Extended Data Table~\ref{si:tab:iface_chem} provides the corresponding summaries.

\subsubsection{Metal element-identity controls}

\paragraph{Amino-acid preferences near metals.}
We selected metal-containing complexes from the 159 protein--nucleic-acid complexes in the FineBio-Inv test set. With all protein positions masked, we compared predicted amino-acid probabilities with metal element identities provided or replaced by the unknown-element category (Fig.~\ref{fig:molecular_context}c). Metal atoms remained in the input when their identities were masked. Coordinates and the element identities of other ligand atoms were unchanged.

For each metal ion, we selected the four protein residues with the nearest C$\alpha$ atoms to define the local set of positions for composition analysis. We combined these selections within each complex, counting each residue once even if it was selected for more than one ion. At these positions, we calculated expected His+Cys and Asp+Glu compositions by summing the probabilities of the amino acids in each group at each position, then averaging across positions.

For each complex, we calculated composition with metal identities provided minus composition with their identities masked. Complexes were grouped by metal content: Mg, Zn or Mg+Zn. Figure~\ref{fig:molecular_context}c reports group means and standard errors, with equal weight for each complex. Groups with fewer than ten complexes were omitted from the summary (Extended Data Table~\ref{si:tab:metal_coord}b).

\subsubsection{RNA--DNA pretraining}
\label{sec:na-transfer-protocol}

We evaluated transfer from RNA to DNA sequence design and from DNA to RNA sequence design. In each direction, we pretrained the model for 50 epochs on the first nucleic-acid type and then trained it for 50 epochs on the second. The control was trained from scratch for 100 epochs on the second type alone. All stages used a learning rate of $10^{-3}$. Within each comparison, the pretrained model and its control used the same training and test sets for the second nucleic-acid type.

After training, we held each model's weights fixed and performed three sequence-generation runs with different sampling seeds. Each run generated one sample per target across the full test set. We evaluated sequence recovery, macro-F1, TM-score and RMSD in each run. Figure~\ref{fig:molecular_context}b reports the mean differences across these three runs, calculated as the pretrained model's score minus the score of the corresponding model trained from scratch. The RMSD difference is negated so that positive values indicate improvement for every metric.

\subsubsection{Ablation study}
\label{sec:component-ablations}

We evaluated encoder architecture and sampling steps on a fixed subset of 200 protein--protein test complexes (Extended Data Table~\ref{tab:component_ablation}a,b). All protein chains were designed together. For each configuration, we generated three samples per complex at temperature 0.1, using the same three sequence-sampling seeds across configurations. Metrics were averaged across samples. For both comparisons, recovery was calculated over all scored design positions within each complex and then averaged across the 200 complexes. Each designed protein chain was aligned independently to its target structure to calculate TM-score. We averaged these scores within each complex and then across complexes, giving each complex equal weight for both metrics. The structural distributions in Fig.~\ref{fig:complex} give equal weight to individual chains.

\paragraph{Encoder variants and depth.}
We trained separate models to compare hierarchical fragment exchange and encoder depth. The reference is the full hierarchical encoder with six blocks. The variant without hierarchy removes the fragment stage while retaining the residue-level updates. The depth variant retains the hierarchy and uses three encoder blocks. All variants use the same form of residue-level message passing and a three-layer coupled flow decoder.

All encoder variants were trained for approximately 100 epochs using the same training seed. Sequence generation used 50 flow steps.

\paragraph{Sampling steps.}
To evaluate the effect of sampling steps, we held the full model with six hierarchical encoder blocks fixed and generated sequences with 20, 50, 100, 200 and 400 equally spaced flow steps (Extended Data Table~\ref{tab:component_ablation}b). The same 200 complexes, design masks, temperature and three sequence-sampling seeds were used throughout.

\subsection{Experimental validation}
\label{sec:methods-wetlab}

\subsubsection{Microbial rhodopsin generation and selection pipeline}
\label{sec:methods-rhodopsin-gen}

We selected five experimentally validated microbial rhodopsin sequences as templates (Supplementary Data~1), two derived from the PDB (PDB \texttt{4pxk} and \texttt{1h2s}) and three from previous studies~\citep{shen2026proteinsage}. For templates not taken from the PDB, structures were first inferred with AlphaFold3 and then used as backbones for sequence redesign with ComplexMPNN. We used the protein structure alone as input for sequence design. We redesigned the full protein sequence for each template (Section~\ref{sec:task-mask-main}) and generated 16 candidates per template at a sampling temperature of 0.1. Initial structural screening required a predicted structural confidence score (pLDDT) $>45$ for the design. We also required TM-score $>0.7$ between the predicted design structure and the template. These criteria retained 52 candidates (Supplementary Data~2).

We next screened transmembrane topology and conserved sequence motifs. Topology was predicted with DeepTMHMM~\citep{hallgren2022deeptmhmm}, retaining only sequences with seven transmembrane helices and an extracellular N-terminus. Retained sequences were then screened against the bacterial rhodopsin PROSITE motifs PS00950 (R-Y-x-[DT]-W-x-[LIVMF]-[ST]-[TV]-P-[LIVM]-[LIVMNQ]-[LIVM]) and PS00327 ([FYIV]-\{ND\}-[FYVG]-[LIVM]-D-[LIVMF]-x-[STA]-K-x-\{K\}-[FY])~\citep{sigrist2026prosite}. In these patterns, x denotes any amino acid, square brackets list allowed amino acids and braces list excluded amino acids. We screened for PS00950 in the third transmembrane helix and PS00327 in the seventh because these regions contain conserved microbial-rhodopsin signatures~\citep{bulzu2022evolutionary,furutani2023ion}. PS00327 is highly restrictive and excluded most candidates, so we relaxed it to the consensus pattern \texttt{D-[LIVMF]-x-[STA]-K}. For designs from template 3, we omitted the PS00327-based motif filter.

Finally, we retained candidates with sequence identity to the template of at least $60\%$ and at most $75\%$~\citep{rice2000emboss}. After filtering, 34 candidates remained, from which 20 were selected for experimental validation.

\subsubsection{Prokaryotic expression of rhodopsin}
\label{sec:methods-rhodopsin-expr}

The coding sequences of candidate type-I microbial rhodopsins were synthesized (Wuhan GeneCreate Biological Engineering Co., Ltd.) and subcloned into the pET21a(+) expression vector via the NcoI and XhoI restriction sites. Constructs were transformed into chemically competent \textit{Escherichia coli} C41(DE3) cells. For each construct, transformed cells were inoculated into 20~mL lysogeny broth (LB) containing ampicillin (100~mg~L$^{-1}$) and cultured at 37$^\circ$C with shaking. At OD$_{600}\approx 0.6$, expression was induced with IPTG (1~mM final) together with all-trans retinal (10~$\mu$M final), and cultures were incubated overnight at 20$^\circ$C with shaking at 120~rpm. Reagents were of analytical grade or higher and used without further purification unless otherwise specified.

Cells were harvested by centrifugation (5{,}000~rpm, 15~min, 20$^\circ$C) and pellets were washed three times with physiological saline (0.9\% NaCl). Pellet color was assessed visually by inverting the tubes as a readout of rhodopsin expression. Rhodopsin expression typically produces visibly colored pellets ranging from orange to magenta or blue~\citep{ernst2014microbial}. Non-expressing or weakly expressing cultures remain pale yellow to light brown, as observed for the empty-vector control.

Rhodopsin experiments were repeated three times using independent samples, with consistent pigmentation results.

\subsubsection{Phylogenetic analysis}
\label{sec:methods-rhodopsin-phylo}

We retrieved and curated 59 microbial rhodopsin sequences spanning 12 classes from public databases and the literature, including proton pumps, ion pumps, channelrhodopsins, and sensory rhodopsins (Supplementary Data~3). We combined these reference sequences with the template sequences and the designs that produced pigmented pellets to construct the phylogenetic tree. Multiple-sequence alignment was performed with MAFFT v7.490 (\texttt{--auto})~\citep{katoh2013mafft}, followed by trimming with trimAl v1.4.1 (\texttt{-automated1})~\citep{capellagutierrez2009trimal} to remove poorly aligned regions. An approximate maximum-likelihood tree was inferred with FastTree~2 v2.1.11~\citep{price2010fasttree} under the JTT+CAT model. Node labels indicate SH-like local support values. The phylogenetic tree was visualized using the tvBOT platform~\citep{xie2023tvbot}, and sequence alignment figures were generated with ggmsa~\citep{zhou2022ggmsa}.

\subsubsection{Zinc-finger design and candidate selection}
\label{sec:methods-zf-selection}

ZIF268 (PDB \texttt{1aay}) was treated as a protein-design task with the DNA duplex and the three structural Zn$^{2+}$ ions held fixed as context (Section~\ref{sec:task-mask-main}). Supplementary Data~4 reports sequences and screening metrics for 128 candidates, comprising all candidates that passed the criteria below and a random sample of those that did not.

Candidates had to meet three screening criteria. Sequence identity to the template had to be at least $60\%$. After refolding the full complex, the predicted protein chain had to have a TM-score of at least $0.9$ against the template protein structure. The tenth-percentile predicted aligned error across the protein--DNA interface had to be at most $1.3$~\AA. In total, 56 candidates met all three criteria, with per-candidate values reported in Supplementary Data~4. We grouped the retained sequences into 22 clusters using MMseqs2~\citep{steinegger2017mmseqs2} (\texttt{--min-seq-id 0.9 -c 1 --cov-mode 0}) and kept one representative per cluster (Supplementary Data~5).

After \texttt{pred85} was recovered almost entirely in the insoluble pellet (Extended Data Fig.~\ref{si:fig:zincfinger_supp}A), we ranked the representatives with the NovoPro solubility predictor and selected the four highest-ranked candidates for expression and binding assays: \texttt{pred109}, \texttt{pred4}, \texttt{pred14} and \texttt{pred79}.

\subsubsection{Expression and purification of designed zinc-finger proteins}
\label{sec:methods-zincfinger-expr}

The coding sequences of the selected designed zinc-finger proteins were synthesized and cloned into the p-SmartI expression vector (vector map in Supplementary Data~6). Recombinant plasmids were transformed into chemically competent \textit{Escherichia coli} BL21(DE3) cells by heat shock. Competent cells were thawed on ice, mixed with plasmid DNA, incubated on ice, heat-shocked at 42$^\circ$C, recovered in antibiotic-free LB, and plated on LB agar containing kanamycin. Single colonies were inoculated into LB with 50~$\mu$g~mL$^{-1}$ kanamycin and cultured overnight at 37$^\circ$C with shaking, diluted into fresh LB, and grown at 37$^\circ$C to OD$_{600}\approx 0.5$--0.8. Expression was induced with 40~$\mu$M IPTG at 18$^\circ$C overnight ($\sim$16~h).

Cell pellets were resuspended in lysis buffer (25~mM Tris-HCl pH~8.0, 100~mM NaCl, 1~mM PMSF, 1~mM DTT, 5\% glycerol), and the cells were disrupted by high-pressure homogenization. The lysate was clarified by centrifugation at 4$^\circ$C, with both soluble and insoluble fractions retained for SDS-PAGE. The clarified supernatant was loaded onto a Ni-affinity column pre-equilibrated with lysis buffer. The column was washed with lysis buffer containing 40--60~mM imidazole, and bound proteins were eluted with 250--300~mM imidazole.

Total lysate, soluble, insoluble, flow-through, wash and elution fractions were analyzed by SDS-PAGE. Protein concentrations were measured by absorbance at 280~nm. Buffer exchange was performed by centrifugal ultrafiltration against imidazole-free lysis buffer, and purified proteins were used immediately or stored at $-80^\circ$C. Native ZIF268 was also purified for use as the positive control in EMSA (Extended Data Fig.~\ref{si:fig:zincfinger_supp}B).

\subsubsection{Electrophoretic mobility shift assay}
\label{sec:methods-emsa}

DNA-binding activity of the purified designed zinc-finger proteins was assessed by electrophoretic mobility shift assay (EMSA). The FAM-labeled DNA probe contained the ZIF268 target sequence 5$'$-ATGACCTGAAAGCGTGGGCGTTCCAGTACGA-3$'$. To prepare the duplex probe before each experiment, complementary oligonucleotides were annealed by heating to 95$^\circ$C, gradually cooling to 25$^\circ$C, and then to 12$^\circ$C.

Binding reactions contained purified protein and DNA probe in 20~$\mu$L binding buffer (50~mM Tris-HCl pH~8.0, 150~mM NaCl, 5\% glycerol, 1~mM DTT, 0.1\% NP-40, 0.1~mM ZnCl$_2$). Reactions were incubated at 37$^\circ$C for 30~min. Samples were then mixed with loading buffer (Biosharp, BL5975A) and loaded onto an 8\% native polyacrylamide gel (Biosharp, BL1491A). Native gel electrophoresis was performed in an EDTA-free HEPES-based running buffer (pH~7.5) at 60--80~V for $\sim$1~h to separate free DNA probe from protein--DNA complexes.

Native ZIF268 was titrated against 100~ng of probe at 1, 2.5, 5, 10, 15 and 20~$\mu$M to set the working range, and the designed proteins were first screened at 5, 15 and 30~$\mu$M. The two designs that shifted the probe were then titrated individually: \texttt{pred14} at 1, 2.5 and 5~$\mu$M and \texttt{pred4} at 30, 40 and 45~$\mu$M, to resolve the shifted complex and free probe in the same lane.

Zinc-finger experiments were repeated three times using independent samples, with consistent results.

\subsection{Use of large language models}

Large language models (LLMs) were used to polish the language and suggest improvements to the structure and formatting of manuscript sections. The authors reviewed and verified the AI-assisted material and take full responsibility for the accuracy and integrity of the manuscript.

\section*{Data availability}

The FineBio-Inv dataset is available at \url{https://www.modelscope.cn/datasets/yijiezhang/FineBio-Inv}. Supplementary Data~1--6 provide rhodopsin and zinc-finger sequences, screening records, phylogenetic sequences and the expression-vector map. Source Data for Fig.~\ref{fig:rhodopsin}b contain cell-pellet photographs of all 20 tested rhodopsin constructs and the empty-vector control. Full SDS-PAGE and EMSA gels underlying Fig.~\ref{fig:zincfinger} and Extended Data Fig.~\ref{si:fig:zincfinger_supp} are provided in Supplementary Information.

\section*{Code availability}

The ComplexMPNN implementation is available at \url{https://github.com/OpenRaiser/ComplexMPNN}.

\section*{Supplementary information}

Supplementary Figs.~1--3 provide the full gel images. Supplementary Data~1--6 accompany this paper as separate files and are described at the end of this document. Cell-pellet images are provided as Source Data for Fig.~\ref{fig:rhodopsin}b.

\section*{Author contributions}

C.T. conceived the study and supervised the work. Y.Z. designed and implemented the model and the training and inference pipeline, ran the computational benchmarks and analyses, and wrote the manuscript. Y.W. performed the protein--DNA wet-lab work, including expression, purification and the electrophoretic mobility shift assays. Q.L. and W.Y. performed the microbial rhodopsin expression and screening experiments. P.L. built the FineBio-Inv dataset. P.L., L.S. and T.X. carried out supporting experiments, compiled and analyzed the results and prepared the figures. D.Z., J.W., T.L., A.Q., O.Z. and C.H. contributed to data curation, analysis and interpretation and commented on the manuscript. S.M., H.W., J.N. and M.B. supervised the work and revised the manuscript. All authors read and approved the final manuscript.

\section*{Competing interests}

The authors declare no competing interests.

\section*{Acknowledgments}\label{sec8}

This work was supported by 2025 Local Supporting Project (PJ-PRJ24DATA001) by Shanghai Artificial Intelligence Laboratory and National Natural Science Foundation of China Project (No. 624B2115). Yijie Zhang received support from the Canada First Research Excellence Fund and the Fonds de recherche du Québec awarded to the D2R Initiative at McGill University.

\newpage

\bibliography{ref}

\clearpage
\section*{Extended Data}
\vspace{-3pt}

\setcounter{figure}{0}
\renewcommand{\thefigure}{\arabic{figure}}
\captionsetup[figure]{name=Extended Data Fig.}

\begin{figure}[htbp]
    \centering

    \begin{subfigure}[b]{0.49\textwidth}
        \includegraphics[width=\textwidth]{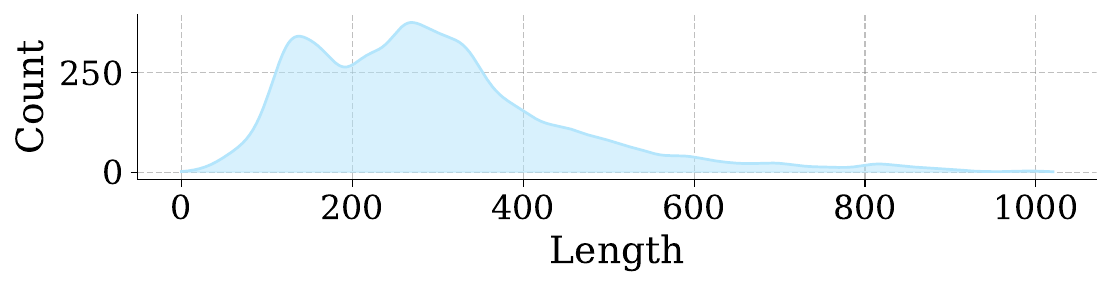}
        \caption{Protein monomer}
    \end{subfigure}
    \hfill
    \begin{subfigure}[b]{0.49\textwidth}
        \includegraphics[width=\textwidth]{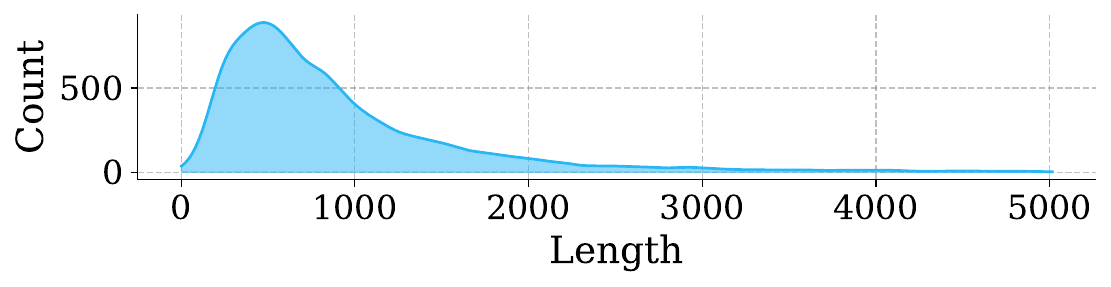}
        \caption{Multi-chain protein}
    \end{subfigure}

    \begin{subfigure}[b]{0.49\textwidth}
        \includegraphics[width=\textwidth]{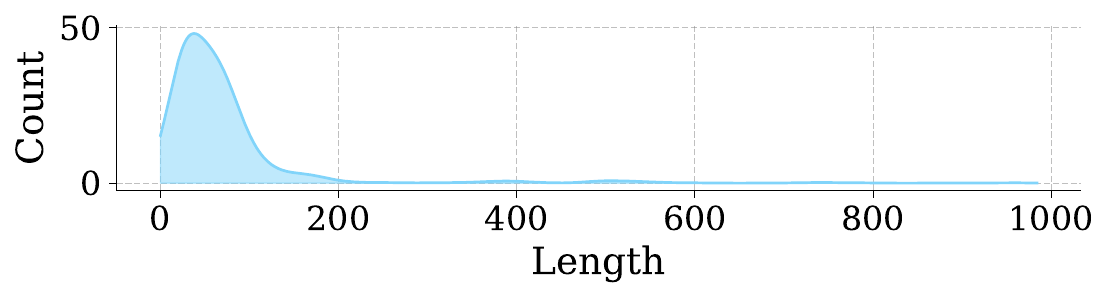}
        \caption{RNA monomer}
    \end{subfigure}
    \hfill
    \begin{subfigure}[b]{0.49\textwidth}
        \includegraphics[width=\textwidth]{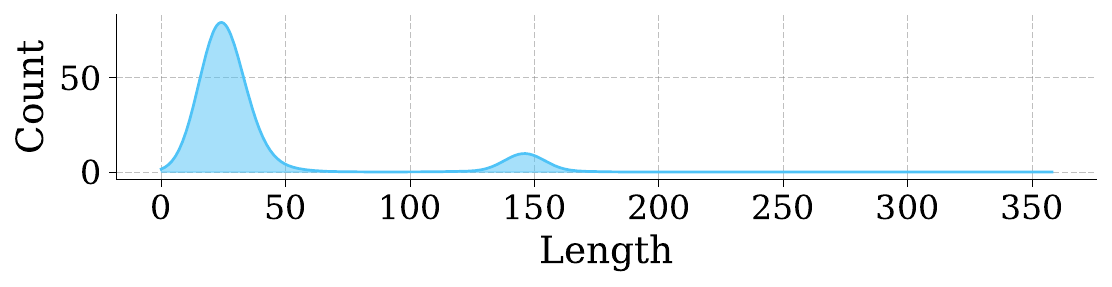}
        \caption{DNA monomer}
    \end{subfigure}

    \begin{subfigure}[t]{0.49\textwidth}
        \includegraphics[width=\textwidth]{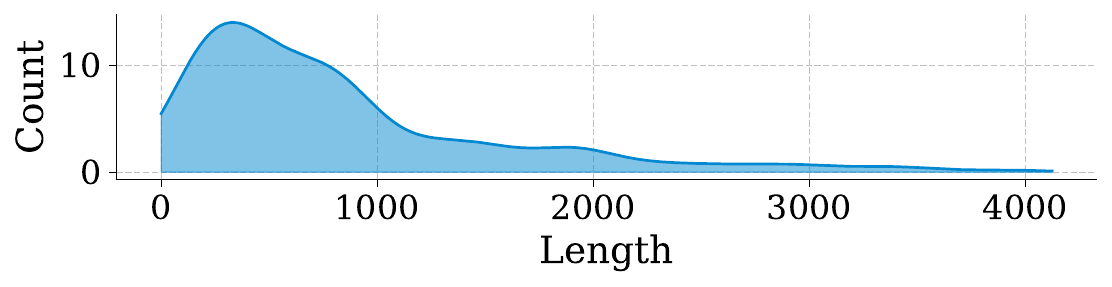}
        \caption{Protein in protein--nucleic-acid complexes}
    \end{subfigure}
    \hfill
    \begin{subfigure}[t]{0.49\textwidth}
        \includegraphics[width=\textwidth]{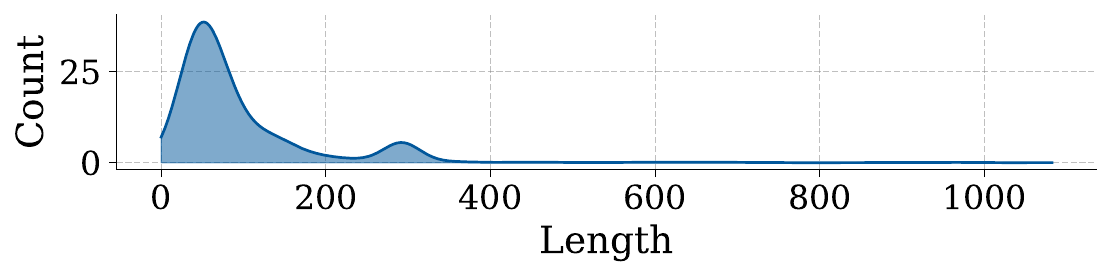}
        \caption{Nucleic acid in protein--nucleic-acid complexes}
    \end{subfigure}

    \caption{\textbf{Sequence-length distributions in FineBio-Inv.} Distributions combine the training, validation and test sets. Panels \textbf{a}, \textbf{c} and \textbf{d} show monomer sequence lengths. Panels \textbf{b}, \textbf{e} and \textbf{f} show the total length of the indicated molecular component within each complex, summed over its constituent chains. Protein lengths are in residues and nucleic-acid lengths in nucleotides.}
    \label{si:fig:length_distributions}
\end{figure}

\clearpage

{\centering
\includegraphics[width=0.85\textwidth]{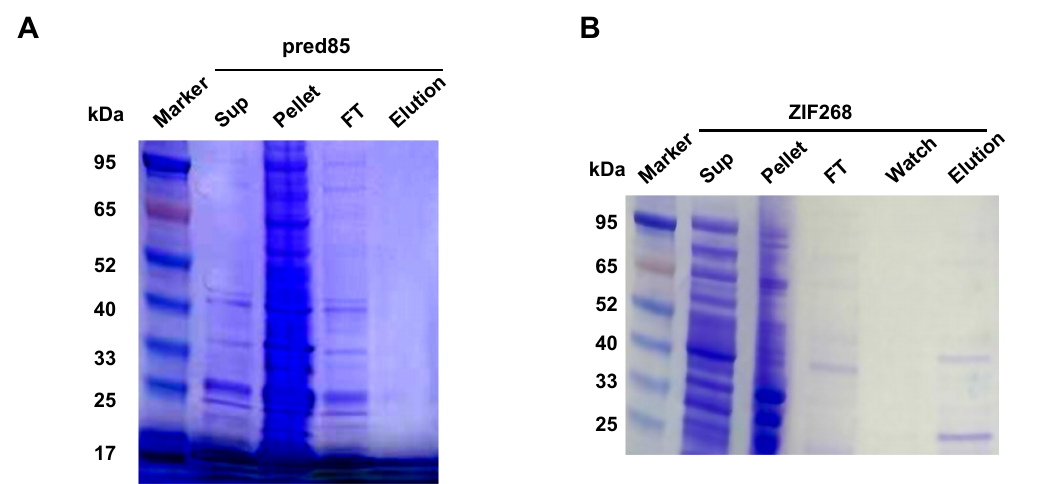}
    \captionof{figure}{\textbf{Expression and purification of \texttt{pred85} and native ZIF268.}
    \textbf{A}, SDS-PAGE analysis showing \texttt{pred85} predominantly in the insoluble pellet.
    \textbf{B}, Purification of native ZIF268 for use as the positive control in EMSA experiments. The expected molecular weight of the zinc-finger proteins is approximately 25~kDa. Sup, supernatant; FT, flow-through. Full gel images are provided in Supplementary Fig.~3.}
    \label{si:fig:zincfinger_supp}
\par}

\setcounter{table}{0}
\renewcommand{\thetable}{\arabic{table}}
\captionsetup[table]{name=Extended Data Table}

\clearpage

{\centering
\small
\captionof{table}{\textbf{Effects of molecular context on predicted amino-acid composition.} Predictions are compared with the nucleic-acid partner present or removed (\textbf{a}) and with metal element identities provided or masked (\textbf{b}). All protein positions are masked. Predicted compositions are calculated from amino-acid probabilities, with each complex weighted equally. Composition values are percentages; changes are reported in percentage points. NA, nucleic acid.
\protect\newline\textbf{a}, Native compositions are calculated from observed residues. Interface residues lie within 10~\AA{} of a nucleic-acid atom; other residues form the non-interface group. Change is the composition with the partner present minus that with the partner removed. Arg+Lys$-$Asp$-$Glu is the fraction of basic residues (Arg+Lys) minus the fraction of acidic residues (Asp+Glu). The hydrophobic group comprises Ala, Val, Leu, Ile, Met, Phe and Trp.
\protect\newline\textbf{b}, Composition is evaluated over the union of the four residues with the nearest C$\alpha$ atoms to each metal, counting each residue once per complex. Coordinates and other ligand identities remain unchanged. For each complex, $\Delta$ is the composition with metal identities provided minus that with their identities masked. \textit{Complexes with $\Delta>0$} gives the number with a positive change; $n$ is the total number of complexes in the group. Mg denotes complexes containing magnesium alone. Only groups with at least ten complexes are shown.}
\label{si:tab:iface_chem}
\label{si:tab:metal_coord}
\setlength{\tabcolsep}{3.8pt}
\renewcommand{\arraystretch}{1.12}

\textbf{a}\quad Nucleic-acid context

\smallskip
\begin{tabular*}{\textwidth}{@{\extracolsep{\fill}}llrrrr@{}}
\toprule
Set & Residue group & \shortstack{Native\\(\%)} & \shortstack{NA present\\(\%)} & \shortstack{NA removed\\(\%)} & Change \\
\midrule
\multirow{6}{*}{\shortstack[l]{All protein-NA\\($n=159$)}}
 & Arg+Lys (interface)      & 18.9 & 19.7 & 13.4 & $+6.3$ \\
 & Arg+Lys (non-interface)  & --   & 13.4 & 12.3 & $+1.1$ \\
 & Asp+Glu (interface)      & 8.2  & 8.3  & 15.0 & $-6.7$ \\
 & Asp+Glu (non-interface)  & --   & 12.0 & 12.3 & $-0.3$ \\
 & \shortstack[l]{Arg+Lys$-$Asp$-$Glu\\(interface)}    & $+10.7$ & $+11.4$ & $-1.6$ & $+13.0$ \\
 & Hydrophobic (interface)   & 30.1 & 30.8 & 32.4 & $-1.6$ \\
\midrule
\multirow{4}{*}{\shortstack[l]{Ternary\\protein--RNA--DNA\\($n=67$)}}
 & Arg+Lys (interface)   & 17.8 & 18.9 & 12.9 & $+6.0$ \\
 & Asp+Glu (interface)   & 8.6  & 8.0  & 14.1 & $-6.1$ \\
 & \shortstack[l]{Arg+Lys$-$Asp$-$Glu\\(interface)} & $+9.2$ & $+11.0$ & $-1.1$ & $+12.1$ \\
 & Hydrophobic (interface)& 31.4 & 33.1 & 34.2 & $-1.1$ \\
\bottomrule
\end{tabular*}

\vspace{10pt}
\textbf{b}\quad Metal element identity

\smallskip
\setlength{\tabcolsep}{3pt}
\begin{tabular*}{\textwidth}{@{\extracolsep{\fill}}lrrrrr@{}}
\toprule
\multirow{2}{*}{Metal} & \multirow{2}{*}{$n$} & \multicolumn{2}{c}{His+Cys} & \multicolumn{2}{c}{Asp+Glu} \\
\cmidrule(lr){3-4} \cmidrule(lr){5-6}
 & & Mean change & \shortstack{Complexes\\with $\Delta>0$} & Mean change & \shortstack{Complexes\\with $\Delta>0$} \\
\midrule
Mg     & 45 & $-0.85$ & 16 & $+4.08$ & 37 \\
Zn     & 24 & $+2.85$ & 19 & $-1.55$ & 3  \\
Mg+Zn  & 11 & $+0.56$ & 6  & $-0.21$ & 5  \\
\bottomrule
\end{tabular*}
\par}

\clearpage

{\centering
\small
\captionof{table}{\textbf{Sequence-level performance on the monomer benchmarks.} Sequence recovery and macro-F1 are reported by length and over all test targets. For proteins, Short, Medium and Long denote $L<100$, $100\leq L<300$ and $300\leq L\leq1000$ residues, with 77, 553 and 710 targets. Overall averages across all 1{,}340 test proteins. For RNA and DNA, the length groups are 0--50, 50--100 and 100--1000 nucleotides. No test DNA monomer exceeds 100 nucleotides. ComplexMPNN-Monomer is trained on protein monomers. ComplexMPNN-RNA and ComplexMPNN-DNA are trained on the corresponding nucleic-acid chain datasets. ComplexMPNN is trained on the complete FineBio-Inv dataset. Best values are in \textbf{bold} and second-best values are \underline{underlined}, with ties marked equally. $\dagger$, RhoDesign is evaluated from its released checkpoint.}
\label{tab:protein_seq}
\label{tab:rna_seq}
\label{tab:dna_seq}
\setlength{\tabcolsep}{3pt}
\begin{tabular}{lcccccccc}
\toprule
\multirow{3}{*}{Model} & \multicolumn{4}{c}{Recovery (\%) $\uparrow$} & \multicolumn{4}{c}{Macro-F1 $\uparrow$} \\
\cmidrule(lr){2-5} \cmidrule(lr){6-9}
 & Short & Medium & Long & Overall & Short & Medium & Long & Overall \\
\midrule
\multicolumn{9}{l}{\textit{Protein monomers}} \\
\midrule
StructGNN & 37.56 & 40.86 & 39.47 & 39.93 & 0.32 & 0.33 & 0.32 & 0.32 \\
GraphTrans & 38.52 & 41.35 & 41.06 & 41.03 & 0.33 & 0.35 & 0.34 & 0.34 \\
GVP & 34.94 & 36.53 & 36.13 & 36.23 & 0.28 & 0.28 & 0.29 & 0.29 \\
PiFold & 42.92 & 47.96 & 49.00 & 48.22 & 0.43 & 0.43 & 0.45 & 0.44 \\
ProteinMPNN & 40.97 & 46.20 & 46.66 & 46.14 & 0.40 & 0.43 & 0.42 & 0.42 \\
\rowcolor{cyan!10}
ComplexMPNN-Monomer & \underline{43.12} & \underline{50.03} & \underline{51.22} & \underline{50.26} & \underline{0.45} & \underline{0.47} & \underline{0.47} & \underline{0.47} \\
\rowcolor{cyan!10}
ComplexMPNN & \textbf{46.18} & \textbf{53.17} & \textbf{54.41} & \textbf{53.43} & \textbf{0.47} & \textbf{0.51} & \textbf{0.54} & \textbf{0.52} \\
\midrule
\multicolumn{9}{l}{\textit{RNA monomers}} \\
\midrule
StructGNN & 51.08 & 48.98 & 43.88 & 47.72 & 0.43 & 0.42 & 0.37 & 0.40 \\
GraphTrans & 55.46 & 56.76 & 52.27 & 55.13 & 0.48 & 0.51 & 0.46 & 0.49 \\
PiFold & 56.15 & 53.99 & 50.20 & 53.16 & 0.49 & 0.48 & 0.44 & 0.46 \\
RDesign & 57.86 & 59.23 & 52.33 & 56.83 & 0.57 & \underline{0.58} & 0.55 & 0.56 \\
gRNAde & 59.45 & 57.46 & 51.66 & 55.97 & 0.58 & 0.57 & 0.53 & 0.56 \\
\rowcolor{gray!10}
RhoDesign$\dagger$ & \textbf{73.16} & \textbf{63.79} & 47.03 & 60.08 & \textbf{0.72} & \textbf{0.62} & 0.43 & \underline{0.57} \\
\rowcolor{cyan!10}
ComplexMPNN-RNA & 59.27 & 61.53 & \textbf{62.07} & \underline{61.32} & 0.58 & \textbf{0.62} & \textbf{0.67} & \textbf{0.62} \\
\rowcolor{cyan!10}
ComplexMPNN & \underline{66.49} & \underline{62.46} & \underline{56.92} & \textbf{61.39} & \underline{0.65} & \textbf{0.62} & \underline{0.59} & \textbf{0.62} \\
\midrule
\multicolumn{9}{l}{\textit{DNA monomers}} \\
\midrule
StructGNN & 45.65 & 27.15 & -- & 39.22 & 0.33 & 0.15 & -- & 0.26 \\
GraphTrans & 52.15 & 41.53 & -- & 48.46 & 0.31 & 0.27 & -- & 0.29 \\
PiFold & 64.89 & 47.06 & -- & 58.69 & 0.45 & 0.39 & -- & 0.43 \\
\rowcolor{cyan!10}
ComplexMPNN-DNA & \underline{69.05} & \textbf{61.03} & -- & \underline{66.26} & \textbf{0.59} & \underline{0.54} & -- & \textbf{0.57} \\
\rowcolor{cyan!10}
ComplexMPNN & \textbf{71.23} & \underline{59.71} & -- & \textbf{67.22} & \underline{0.56} & \textbf{0.55} & -- & \underline{0.56} \\
\bottomrule
\end{tabular}
\par}

\clearpage

{\centering
\makebox[\textwidth][c]{%
\begin{minipage}{1.18\textwidth}
\centering
\scriptsize
\captionof{table}{\textbf{Structural metrics on the monomer benchmarks.} AlphaFold3 predictions of designed sequences are compared with native structures using RMSD, TM-score and success rate. Length bins and model suffixes follow Extended Data Table~\ref{tab:protein_seq}. Protein Overall results average across the 77 short, 553 medium and 710 long targets. Success requires TM-score $>0.5$ for proteins, TM-score $>0.4$ for RNA, or TM-score $>0.3$ and RMSD $<3$~\AA{} for DNA. Best values are in \textbf{bold} and second-best values are \underline{underlined}, with ties marked equally. $\dagger$, RhoDesign is evaluated from its released checkpoint.}
\label{tab:prot_structure}
\label{tab:rna_structure}
\label{tab:dna_structure}
\setlength{\tabcolsep}{0.4mm}
\begin{tabular}{lcccccccccccc}
\toprule
\multirow{3}{*}{Model} & \multicolumn{4}{c}{RMSD (\AA) ($\downarrow$)} & \multicolumn{4}{c}{TM-score ($\uparrow$)} & \multicolumn{4}{c}{Success \% ($\uparrow$)} \\
\cmidrule(lr){2-5} \cmidrule(lr){6-9} \cmidrule(lr){10-13}
 & Short & Medium & Long & Overall & Short & Medium & Long & Overall & Short & Medium & Long & Overall \\
\midrule
\multicolumn{13}{l}{\textit{Protein monomers}} \\
\midrule
StructGNN & 2.34 & 4.24 & 5.90 & 5.01 & 0.636 & 0.510 & 0.376 & 0.446 & 72.7 & 44.1 & 17.5 & 31.6 \\
GraphTrans & 2.37 & 4.15 & 5.84 & 4.94 & 0.636 & 0.520 & 0.386 & 0.456 & 74.0 & 47.2 & 18.5 & 33.5 \\
GVP & 2.69 & 4.47 & 6.14 & 5.25 & 0.576 & 0.471 & 0.354 & 0.415 & 63.6 & 38.0 & 14.5 & 27.0 \\
PiFold & 2.39 & 4.10 & 5.77 & 4.89 & \underline{0.663} & 0.531 & 0.398 & 0.468 & \underline{77.9} & 47.0 & 22.2 & 35.6 \\
ProteinMPNN & 2.35 & 4.10 & 5.84 & 4.92 & 0.641 & \underline{0.532} & 0.385 & 0.460 & \underline{77.9} & 48.6 & 19.5 & 34.9 \\
\rowcolor{cyan!10}
ComplexMPNN-Monomer & \textbf{2.08} & \textbf{3.91} & \underline{5.62} & \underline{4.71} & \textbf{0.694} & \textbf{0.549} & \underline{0.435} & \underline{0.497} & 74.0 & \underline{49.0} & \underline{24.0} & \underline{37.2} \\
\rowcolor{cyan!10}
ComplexMPNN & \underline{2.11} & \underline{3.92} & \textbf{5.29} & \textbf{4.54} & \textbf{0.694} & \textbf{0.549} & \textbf{0.460} & \textbf{0.510} & \textbf{79.2} & \textbf{49.9} & \textbf{32.0} & \textbf{42.1} \\
\midrule
\multicolumn{13}{l}{\textit{RNA monomers}} \\
\midrule
StructGNN & 3.20 & 3.50 & 5.98 & 4.23 & 0.274 & 0.276 & 0.188 & 0.248 & 0.0 & 0.0 & 0.0 & 0.0 \\
GraphTrans & \textbf{2.54} & 3.35 & 6.18 & 4.11 & \underline{0.358} & 0.285 & 0.189 & 0.267 & \textbf{33.3} & 0.0 & 0.0 & 5.6 \\
PiFold & 3.09 & 3.62 & \underline{5.76} & 4.20 & 0.291 & 0.281 & 0.181 & 0.251 & \underline{22.2} & 3.6 & 0.0 & 5.6 \\
RDesign & 2.87 & 3.23 & 6.02 & 4.05 & 0.333 & 0.379 & 0.250 & 0.331 & \underline{22.2} & 32.1 & 11.8 & 24.1 \\
gRNAde & 2.91 & \textbf{2.85} & 6.13 & 3.89 & 0.349 & 0.396 & 0.248 & 0.341 & 11.1 & \textbf{46.4} & 11.8 & \underline{29.6} \\
\rowcolor{gray!10}
RhoDesign$\dagger$ & 2.77 & 3.30 & 5.99 & 4.06 & 0.353 & 0.318 & 0.213 & 0.290 & \textbf{33.3} & 7.1 & 5.9 & 11.1 \\
\rowcolor{cyan!10}
ComplexMPNN-RNA & 2.84 & 2.96 & 5.87 & \underline{3.86} & 0.341 & \textbf{0.407} & \underline{0.280} & \underline{0.356} & \underline{22.2} & \underline{42.9} & \underline{17.6} & \textbf{31.5} \\
\rowcolor{cyan!10}
ComplexMPNN & \underline{2.65} & \underline{2.94} & \textbf{5.66} & \textbf{3.75} & \textbf{0.367} & \underline{0.399} & \textbf{0.332} & \textbf{0.373} & 11.1 & 35.7 & \textbf{35.3} & \textbf{31.5} \\
\midrule
\multicolumn{13}{l}{\textit{DNA monomers}} \\
\midrule
StructGNN & 2.41 & 3.28 & -- & 2.71 & 0.145 & \underline{0.244} & -- & 0.180 & 13.3 & \textbf{25.0} & -- & 17.4 \\
GraphTrans & 2.57 & 3.85 & -- & 3.02 & 0.166 & 0.167 & -- & 0.166 & 26.7 & \underline{0.0} & -- & 17.4 \\
PiFold & 2.56 & \underline{3.14} & -- & 2.76 & 0.173 & 0.238 & -- & 0.196 & 33.3 & \textbf{25.0} & -- & 30.4 \\
\rowcolor{cyan!10}
ComplexMPNN-DNA & \underline{2.27} & 3.16 & -- & \underline{2.58} & \underline{0.203} & 0.243 & -- & \underline{0.217} & \underline{40.0} & \textbf{25.0} & -- & \underline{34.8} \\
\rowcolor{cyan!10}
ComplexMPNN & \textbf{2.18} & \textbf{3.07} & -- & \textbf{2.49} & \textbf{0.243} & \textbf{0.256} & -- & \textbf{0.247} & \textbf{60.0} & \textbf{25.0} & -- & \textbf{47.8} \\
\bottomrule
\end{tabular}
\end{minipage}%
}
\par}

\clearpage

{\centering
\small
\captionof{table}{\textbf{Nucleic-acid design with a fixed protein.}
ComplexMPNN uses the complex structure and native protein sequence. RhoDesign and gRNAde use the RNA structure alone. Short, Medium and Long denote fewer than 50, 50--99 and 100--1{,}000 designed nucleotides. The 189 RNA chains comprise 112 short, 39 medium and 38 long chains. The 272 DNA chains comprise 257 short, 9 medium and 6 long chains. We average recovery and macro-F1 across chains, giving each chain equal weight. For gRNAde and RhoDesign, we estimated overall macro-F1 by weighting the rounded group means by chain count. The highest RNA score in each column is in \textbf{bold}. $\dagger$, RhoDesign uses its released checkpoint. We retrained gRNAde on the FineBio-Inv RNA monomer training set.}
\label{tab:na_design_final_split}

\smallskip
\setlength{\tabcolsep}{0.8mm}
\begin{tabularx}{\textwidth}{l *{8}{>{\centering\arraybackslash}X}}
\toprule
\multirow{2}{*}{Model} & \multicolumn{4}{c}{Recovery (\%) $\uparrow$} & \multicolumn{4}{c}{Macro-F1 $\uparrow$} \\
\cmidrule(lr){2-5} \cmidrule(lr){6-9}
& Short & Medium & Long & Overall & Short & Medium & Long & Overall \\
\midrule
\rowcolor[HTML]{EFEFEF}
\multicolumn{9}{l}{\textit{\textbf{RNA design}}} \\
gRNAde & 34.77 & 36.09 & \textbf{49.40} & 37.98 & 0.269 & 0.293 & \textbf{0.485} & 0.317 \\
\rowcolor{gray!10}
RhoDesign$\dagger$ & 46.90 & \textbf{51.15} & 42.43 & \textbf{46.89} & 0.406 & \textbf{0.468} & 0.425 & \textbf{0.423} \\
\rowcolor{cyan!10}
ComplexMPNN & \textbf{47.10} & 38.80 & 43.82 & 44.73 & \textbf{0.430} & 0.373 & 0.431 & 0.418 \\
\midrule
\rowcolor[HTML]{EFEFEF}
\multicolumn{9}{l}{\textit{\textbf{DNA design}}} \\
\rowcolor{cyan!10}
ComplexMPNN & 49.32 & 42.01 & 49.77 & 49.09 & 0.450 & 0.415 & 0.379 & 0.447 \\
\bottomrule
\end{tabularx}
\par}

\clearpage

{\centering
\small
\captionof{table}{\textbf{Comparison with NA-MPNN.} ComplexMPNN and the released NA-MPNN design checkpoint are evaluated on matched targets, with one sample per structure at temperature 0.1.
\textbf{a}, Sequence recovery, TM-score and RMSD on 52 RNA monomers, separated into 26 structures present in NA-MPNN's training set and 26 absent from both models' training and validation sets. Structural metrics compare AlphaFold3 predictions with native structures.
\textbf{b}, Nucleic-acid sequence recovery with the native protein sequence fixed, on 44 complexes absent from both models' training and validation sets. All nucleic-acid chains are designed together; rows summarize recovery over all nucleic-acid, RNA or DNA positions. The DNA summary includes the 25 complexes containing DNA.}
\label{tab:na_mpnn_leakage}
\label{tab:na_mpnn_complex}

\textbf{a}\quad RNA monomers, by training-set overlap

\smallskip
\begin{tabular}{llcc}
\toprule
Metric & Subset ($n$) & ComplexMPNN & NA-MPNN \\
\midrule
\multirow{2}{*}{Recovery (\%)}   & Shared held-out (26) & 63.24 & 62.43 \\
                                 & Training overlap (26)       & 59.28 & 74.24 \\
\midrule
\multirow{2}{*}{TM-score}        & Shared held-out (26) & 0.38 & 0.37 \\
                                 & Training overlap (26)       & 0.38 & 0.43 \\
\midrule
\multirow{2}{*}{RMSD (\AA)}      & Shared held-out (26) & 4.2  & 4.4  \\
                                 & Training overlap (26)       & 2.8  & 2.8  \\
\bottomrule
\end{tabular}

\vspace{10pt}
\textbf{b}\quad Protein--nucleic-acid complexes, protein held fixed

\smallskip
\begin{tabular}{lccc}
\toprule
\multirow{2}{*}{Scored positions} & \multirow{2}{*}{$n$} & \multicolumn{2}{c}{Recovery (\%)} \\
\cmidrule(lr){3-4}
 & & ComplexMPNN & NA-MPNN \\
\midrule
All nucleic acid & 44 & 39.88 & 39.47 \\
RNA              & 44 & 39.32 & 40.95 \\
DNA              & 25 & 39.97 & 36.31 \\
\bottomrule
\end{tabular}
\par}

\clearpage

{\centering
\small
\captionof{table}{\textbf{Ablation study.}
\textbf{a}, Encoder ablations on a fixed subset of 200 protein--protein test complexes, using three coupled-flow decoder layers and 50 sampling steps. Each variant changes hierarchy or encoder depth relative to the full model, retaining the same form of residue-level message passing. Encoder depth is given as the number of blocks. w/o, without; w/, with.
\textbf{b}, Sampling-step comparison using the model with six hierarchical encoder blocks in \textbf{a} and the same 200 complexes. For both comparisons, temperature is 0.1, and results are averaged over three sequence-sampling runs using the same seeds across configurations.
Recovery is averaged across complexes. TM-score is calculated independently for each designed protein chain, averaged within each complex and then across complexes.}
\label{tab:component_ablation}
\label{tab:sampling_steps}

\medskip
\setlength{\tabcolsep}{4pt}
\renewcommand{\arraystretch}{1.12}

\begin{tabularx}{\textwidth}{@{}Xccc@{}}
\toprule
\multicolumn{4}{@{}l}{\textbf{a}\quad Encoder ablations ($n=200$)}\\
\midrule
Variant & Encoder blocks & \makecell{Recovery\\(\%)} & TM-score \\
\midrule
ComplexMPNN (full) & 6 & 52.44 & 0.7448 \\
w/o hierarchy & 6 & 50.12 & 0.7278 \\
w/ 3 encoder blocks & 3 & 49.23 & 0.7425 \\
\bottomrule
\end{tabularx}

\vspace{8pt}
\begin{tabularx}{\textwidth}{@{}Xcc@{}}
\toprule
\multicolumn{3}{@{}l}{\textbf{b}\quad Flow sampling steps ($n=200$)}\\
\midrule
Flow steps & Recovery (\%) & TM-score \\
\midrule
20  & 52.50 & 0.7234 \\
50  & 52.44 & 0.7448 \\
100 & 52.43 & 0.7372 \\
200 & 52.47 & 0.7455 \\
400 & 52.53 & 0.7285 \\
\bottomrule
\end{tabularx}

\par}

\clearpage

\section*{Supplementary Data}

The following data files are provided separately with this paper.

\begin{itemize}
    \item \textbf{Supplementary Data 1.} Five experimentally validated microbial rhodopsin template sequences used for sequence redesign (two from the PDB, three from previous studies).
    \item \textbf{Supplementary Data 2.} The 52 ComplexMPNN-generated rhodopsin candidate sequences passing the pLDDT $>45$ and TM-score $>0.7$ filters, with per-candidate metrics, the 34 sequences retained after topology, motif and sequence-identity screening, and the 20 sequences selected for experimental validation. The five positive designs are identified in the Result column. An additional row records the empty-vector control.
    \item \textbf{Supplementary Data 3.} The 69 sequences used to construct the phylogenetic tree: 59 microbial rhodopsin reference sequences spanning 12 classes, five templates and five positive designs.
    \item \textbf{Supplementary Data 4.} A subset of 128 ComplexMPNN-generated ZIF268-derived zinc-finger candidate sequences with screening metrics, comprising all 56 candidates that passed screening and 72 randomly selected candidates that did not.
    \item \textbf{Supplementary Data 5.} The 22 MMseqs2 cluster-representative zinc-finger sequences with screening metrics, including the four designs selected for expression and EMSA: \texttt{pred109}, \texttt{pred4}, \texttt{pred14} and \texttt{pred79}.
    \item \textbf{Supplementary Data 6.} Map of the p-SmartI expression vector used for the designed zinc-finger proteins.
    \end{itemize}

\paragraph{Source Data.}
Source Data provided with this paper include the complete set of \textit{E.\,coli} cell-pellet photographs for all 20 experimentally tested rhodopsin constructs and the empty-vector control (underlying Fig.~\ref{fig:rhodopsin}b).

\end{document}